\documentclass[trackchanges,twocolumn]{aastex701}
\usepackage{amsmath}
\begin{document}

\title{Measuring the 3D acceleration of a high-velocity star at 0.07 pc from the Galactic Center black hole: \\ constraints on the extended mass distribution and dynamical origins}

\author[0009-0004-0026-7757]{Zo\"e Haggard}
\email{zohaggard@astro.ucla.edu}
\affiliation{Department of Physics and Astronomy, University of California, Los Angeles, USA}
\correspondingauthor{Zo\"e Haggard}
\email{zohaggard@astro.ucla.edu}
\author[0000-0003-3230-5055]{Andrea M. Ghez} 
\email{ghez@astro.ucla.edu}
\affiliation{Department of Physics and Astronomy, University of California, Los Angeles, USA}
\author[0000-0003-2874-1196]{Matthew Hosek}
\altaffiliation{Brinston Prize Fellow}
\email{@astro.ucla.edu}
\affiliation{Department of Physics and Astronomy, University of California, Los Angeles, USA}
\author[0000-0001-9554-6062]{Tuan Do}
\email{tdo@astro.ucla.edu}
\affiliation{Department of Physics and Astronomy, University of California, Los Angeles, USA}
\author[0000-0001-7017-8582]{Rory Bentley}
\email{@astro.ucla.edu}
\affiliation{Department of Physics and Astronomy, University of California, Los Angeles, USA}
\author[0000-0001-5972-663X]{Shoko Sakai}
\email{shoko@astro.ucla.edu}
\affiliation{Department of Physics and Astronomy, University of California, Los Angeles, USA}
\author[0000-0002-9802-9279]{Smadar Naoz}
\email{snaoz@astro.ucla.edu}
\affiliation{Department of Physics and Astronomy, University of California, Los Angeles, USA}
\author[0000-0002-6753-2066]{Kalvyn Adams}
\email{@astro.ucla.edu}
\affiliation{Department of Physics and Astronomy, University of California, Los Angeles, USA}
\author[0009-0004-0573-0472]{Shrivali Chakraborty}
\email{@astro.ucla.edu}
\affiliation{Department of Physics and Astronomy, University of California, Los Angeles, USA}
\author[0000-0001-5800-3093]{Anna Ciurlo}
\email{aciurlo@astro.ucla.edu}
\affiliation{Department of Physics and Astronomy, University of California, Los Angeles, USA}
\author[0009-0005-3040-780X]{Ian Faversani}
\email{@g.ucla.edu}
\affiliation{Department of Physics and Astronomy, University of California, Los Angeles, USA}
\author[0000-0002-7452-1496]{Eulalia Gallego-Cano}
\email{@astro.ucla.edu}
\affiliation{Department of Physics and Astronomy, University of California, Los Angeles, USA}
\author[0000-0002-2836-117X]{Abhimat K. Gautam}
\email{abhimat@ucla.edu}
\affiliation{Department of Physics and Astronomy, University of California, Los Angeles, USA}
\author[0009-0005-0419-4038]{Sean Granados}
\email{seangranados@g.ucla.edu}
\affiliation{Department of Physics and Astronomy, University of California, Los Angeles, USA}
\author[0009-0008-8051-0831]{Gurmeher Kathuria}
\email{@astro.ucla.edu}
\affiliation{Department of Physics and Astronomy, University of California, Los Angeles, USA}
\author[0000-0001-9611-0009]{Jessica R. Lu}
\email{jlu.astro@berkeley.edu}
\affiliation{Department of Physics and Astronomy, University of California, Berkeley, USA}
\author[]{Gregory Martinez}
\email{@astro.ucla.edu}
\affiliation{Department of Physics and Astronomy, University of California, Los Angeles, USA}
\author[0000-0002-6753-2066]{Mark R. Morris}
\email{@astro.ucla.edu}
\affiliation{Department of Physics and Astronomy, University of California, Los Angeles, USA}

\begin{abstract}
In this Letter, with nearly 20 years of proper motion and radial velocity data, we report the kinematics of the significantly locally unbound star, S1-13, which is within 0.07~pc of our Galaxy's supermassive black hole (SMBH). Due to its measured Doppler \textit{and} proper motion accelerations, S1-13 is the most distant known late-type star from Sgr A* that is able to probe the amount of extended mass beyond the SMBH ($M_{EM}$) within its 3D distance, extending the radius over which we can measure $M_{EM}$ to 0.07 pc. From current observations, we derive an upper limit of $5.5\times10^{5}M_{\odot}$ of extended mass within S1-13's radius, which would suggest the need for a break in the mass distribution. High-precision RV observations are expected to greatly improve this measurement within the next few years. While S1-13 is moving at too high a velocity to be locally bound, orbit integrations constrain this star to be bound to the Galaxy, with a maximum apoapse distance of 100~pc and a most recent closest approach distance to the SMBH of 0.04~pc. S1-13's extreme orbit is most likely the result of dynamical interactions unique to galactic centers. While our measurements likely rule out the Hills mechanism occurring at 0.04 pc, we cannot distinguish between other producers (stellar collisions, supernova ejections, etc.). Building up the population of stars like S1-13 is vital for understanding these processes and the unique dynamics that shape nuclear star clusters. 
\end{abstract}

\section{Introduction}
The Galactic Center (GC) is the only place in which individual stellar motion in nuclear star clusters (NSC) can be resolved on milliparsec scales, making it a unique testbed for understanding stellar dynamics within NSCs. Most notably, measurements of stellar orbits have proved the existence of a $4 \times 10^{6} M_{\odot}$ black hole coincident with the bright radio source, Sgr~A* (e.g. \citealt{Genzel_1997, Ghez_1998, Ghez_2000, Schoedel_2002, Eisenhauer_2003}). Surrounding this SMBH is the dense NSC, with a total mass of $1\times10^{7}$ within 3 pc (e.g. \citealt{Schoedel_2009, Chatzopoulos_2015, Schoedel_2020, Gallego-Cano_2020})

The dynamical evolution of the NSC is heavily influenced by the central SMBH. Theoretical models predict a cusp in the surrounding stellar mass distribution, characterized by a power-law density profile, 
\begin{equation}
    \rho = \rho_{0}\left(\frac{r}{r_{0}}\right)^{-\gamma}
    \label{eq:power_law}
\end{equation}
where $r$ is the 3D distance from the SMBH, $r_{0}$ is the normalizing radius, $\rho_{0}$ is the density of material inside $r_{0}$, and $\gamma$ is the cusp slope. It is expected that the stellar density should sharply increase towards the SMBH, with a slope $\gamma = 3/2 - 7/4$ \citep[e.g.,][]{Peebles_1972,Bahcall_1977}. The density distribution for stellar-mass black hole (BH) remnants is expected to be even steeper due to mass segregation, dynamical friction, and 2-body interactions: $\gamma \sim 2-3$ (e.g., \citealt{Alexander_2009, Fragione_2018}). Previous works found no evidence for a cusp in the distribution of late-type giants (e.g., \citealt{Do_2009, Bartko_2010}), while other studies found evidence for a cusp using fainter stars or diffuse stellar light (e.g., \citealt{GallegoCano_2018, Schoedel_2018}). Furthermore, X-ray observations reported by \cite{Hailey_2018} show evidence for a concentration of stellar-mass black holes around Sgr A*. 

Observations of the stellar population in the GC, however, are challenging due to high interstellar extinction and crowding, which limit the detection of stars, particularly at faint magnitudes. The kinematics of stars, then, provides an alternate approach to understanding the mass distribution at the GC. While early work by \citealt{Reid_2007} used the high excess 3D velocity of IRS9 to estimate the implied extended mass with its radius, this work had to assume an line of sight distance due to no measured accelerations. Currently, the only orbital constraints on extended mass are with short-period stars (i.e. S0-2/S2), which only probe the amount of extended mass within 0.01~pc, S0-2's apoapse distance (see \citealt{GRAVITY_2024} and Ghez et al. 2026, submitted).

In this Letter, we report the kinematics of S1-13 and highlight new acceleration measurements. The accelerations of S1-13 provide the most extended direct measurement of the mass surrounding the SMBH. While it has been suggested that S1-13 is locally unbound from the SMBH-only potential (e.g., \citealt{Trippe_2008, Gillessen_2017}), we show that the star S1-13 is very likely moving too fast to be locally bound, even when accounting for possible extended mass. But while S1-13 is locally unbound, orbit integrations show that it remains bound to the galaxy; its extreme orbit is likely the result of dynamical interactions. In Section \ref{sec:data_and_obs}, we report the observations. Section~\ref{sec:methods} outlines the methods employed for modeling S1-13's orbital motion and deriving parameters of interest (i.e. $M_{EM}$). In Section~\ref{sec:results}, we present the results of our parameter derivations. Finally, in Section~\ref{sec:discussion} we discuss the implications for extended mass and dynamical channels for the formation of S1-13's orbit.

\section{Data \& Observations} \label{sec:data_and_obs}
\begin{figure*}[h]
\centering
\includegraphics[width=0.40\textwidth]{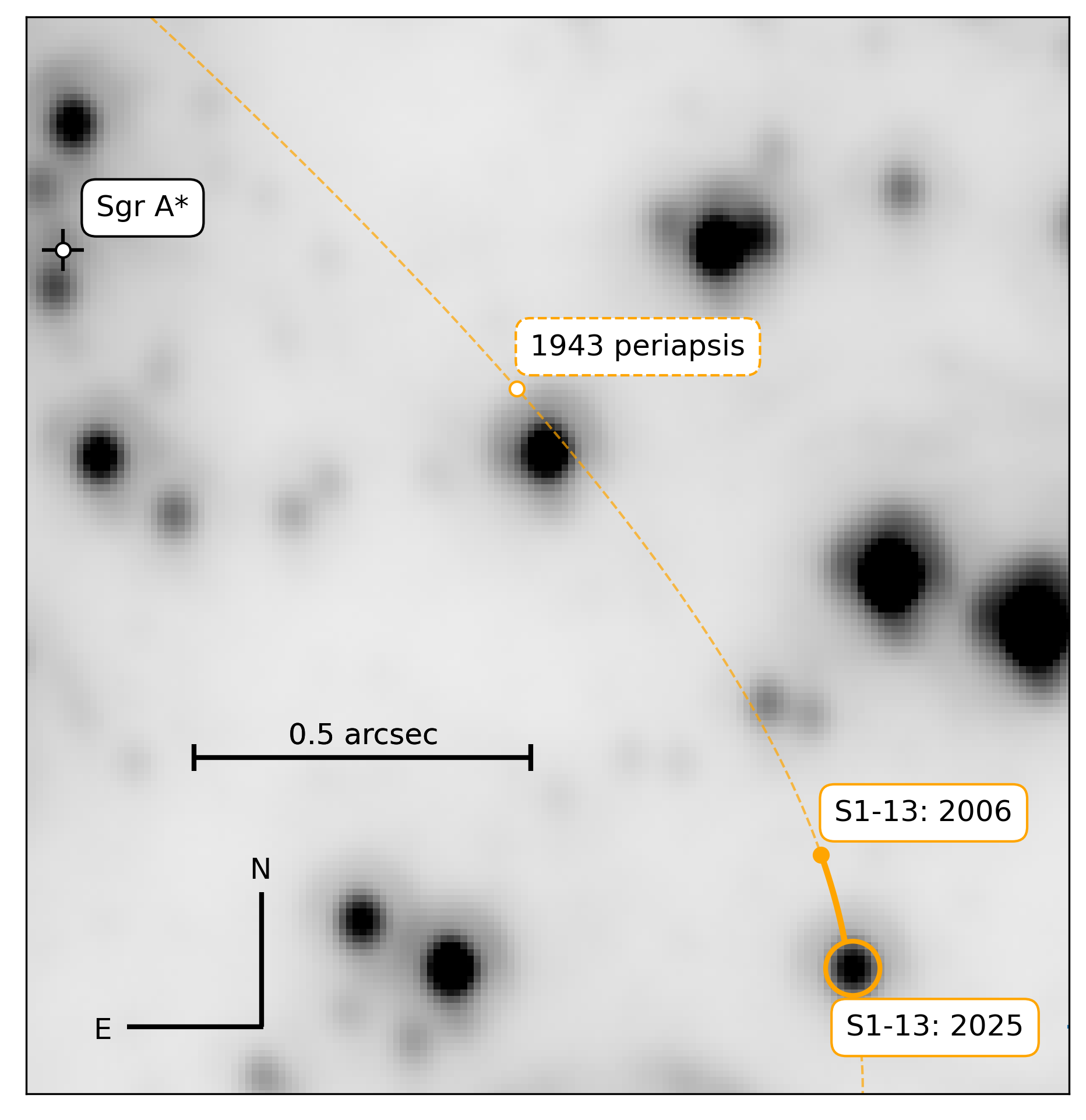}
\includegraphics[width=0.45\textwidth]{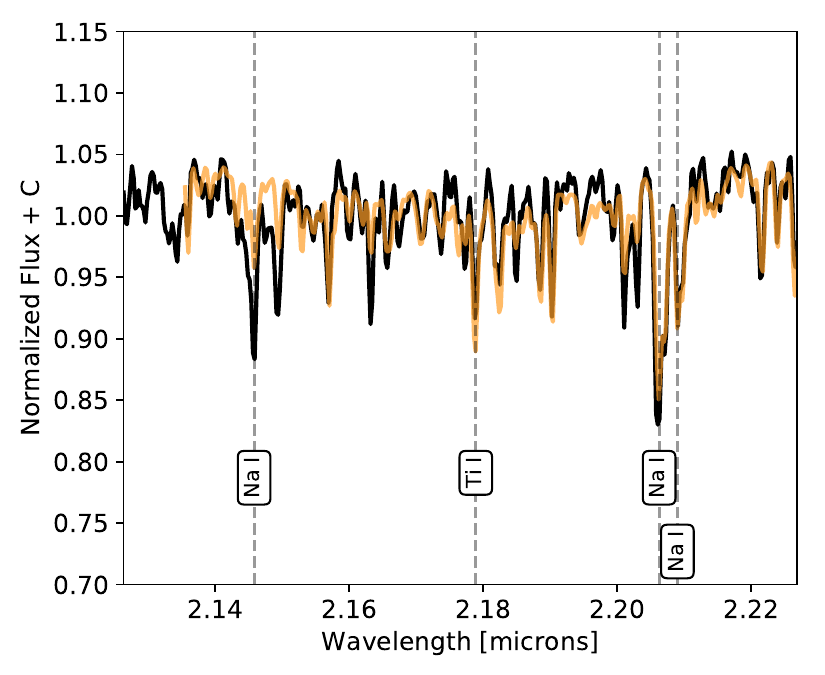}
\caption{(\textit{Left}) S1-13's location on the plane of the sky in the 2025-05-12 epoch. Its orbit from 2006 to the last astrometric observation in 2025 is marked with a orange solid arc. The dotted orange line corresponds to the unobserved portion of the orbit (past and future prediction), with the most recent periapsis time being around 1943. (\textit{Right}) Stacked S1-13 spectrum of all the OSIRIS data (black). The RV measurements are primarily driven by the NaI lines. As an example, the spectral fit for the 2020-07-30 data is overplotted in orange.}
\label{fig:observations}
\end{figure*}

All data used in this study are from the W.M. Keck Observatory's Galactic Center Orbits Initiative (GCOI; PI: A.Ghez). For astrometric measurements, we use adaptive optics observations taken with the NIRC2 imager from 2006 to 2025 in its narrow-field mode (around 10'' x 10'' at a plate scale of 9.9 mas/pixel) with the K' filter ($\mathrm{\lambda}_{0}=2.124$ $\mathrm{\mu}$m, $\mathrm{\Delta\lambda}_{0}=0.351$ $\mathrm{\mu}$m) (\citealt{vanDam_2006, Wizinowich_2006}). Epochs up to May 2023 are reported in Ghez et al. 2026 (submitted), while the rest are newly reported observations. Stars are identified and characterized using the iterative PSF fitting code \texttt{StarFinder} by \citealt{Diolaiti_2000} with additional optimizations made in \citealt{Witzel_2016,Terry_2023}. We also apply an additional non-linearity correction as in \citealt{Haggard_2024}, which follows the work by \citealt{Metchev_2009}. The detections for S1-13 in each epoch are transformed into a common astrometric reference frame (see \citealt{Sakai_2019} and \citealt{Sakai_2026} for further discussion about the construction of the reference frame), in which Sgr~A* is at rest and at the origin. The location of S1-13 relative to Sgr~A* is marked on the left of Figure \ref{fig:observations}, along with the inferred projected orbit (discussed in Section~\ref{sec:galpy}) plotted on the sky plane. All astrometric measurements are reported in Table \ref{tab:astrometry} in Appendix \ref{app:obs}. 

The radial velocities (RV) used for S1-13 span from 2006 through 2026. Spectra up through 2018 are published in \citealt{Chu_2023}, while the rest are newly reported. All new observations use the Kn3 filter (2.121–2.229 $\mu$m) on the OSIRIS spectrograph (R $\sim$ 4000, \citealt{Larkin_2006}). S1-13's spectra are modeled using the Bayesian inference tool \texttt{starkit} (\citealt{Starkit_2015}) and compared to spectra in the BOSZ grid (\citealt{Bohlin_2017}); a more detailed description of \texttt{starkit} is presented in \cite{Do_2018, Do_2019}. Fitted RVs are then corrected for the local standard of rest with respect to the GC. All reported RVs have a signal-to-noise (SNR) of at least 10. An example stacked spectrum is presented in the right panel of Figure~\ref{fig:observations}. Because S1-13 is a late-type star (K or M giant, see \citealt{Do_2009, Chu_2023}), the RV measurements are primarily driven by the NaI doublet. All RV measurements are reported in Table \ref{tab:rv} in Appendix \ref{app:obs}.

\section{Methods} \label{sec:methods}

\begin{figure*}[h]
\includegraphics[width=0.98\textwidth]{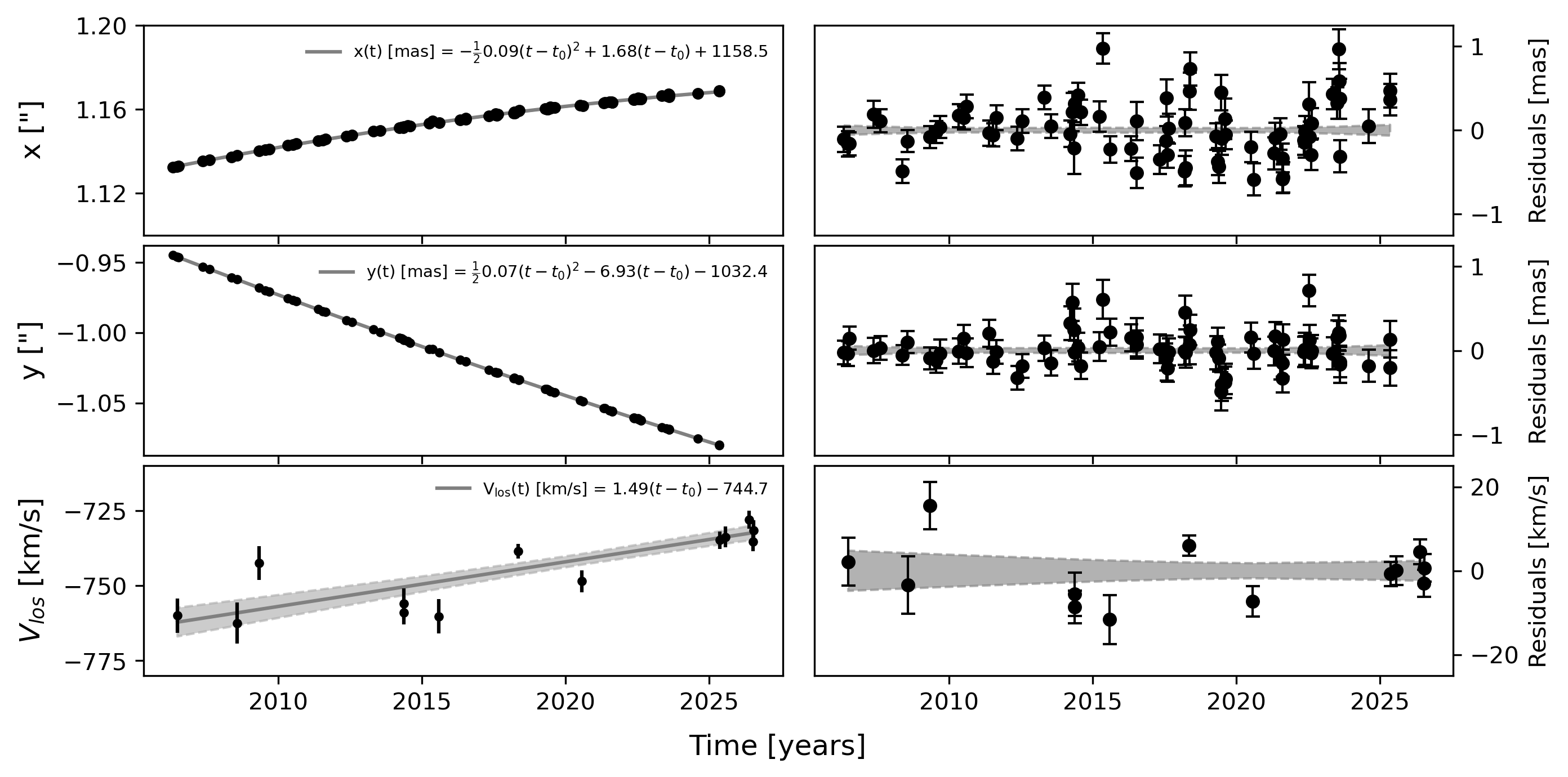}
\caption{(\textit{Left}) Fitted kinematic models for astrometry (top and middle) and $V_{los}$ (bottom) assuming a $t_{0} = 2018.2$. The best-fit kinematic models for the astrometric observations include an acceleration term in both $x$ and $y$. The $V_{los}$ measurements prefer a linear fit over a 0th-order (flat) polynomial. For all model fits, the 68\% confidence region is marked in gray. (\textit{Right}) Residuals from best-fit kinematic models for astrometry (top and middle, note the units are in mas) and $V_{los}$ (bottom). The gray is the 68\% confidence region from the model fit errors.}
\label{fig:accelerations}
\end{figure*}

\subsection{Kinematic modeling: measuring accelerations, velocities, and positions}
\begin{figure*}[t!]
\centering
\includegraphics[width=0.43\textwidth]{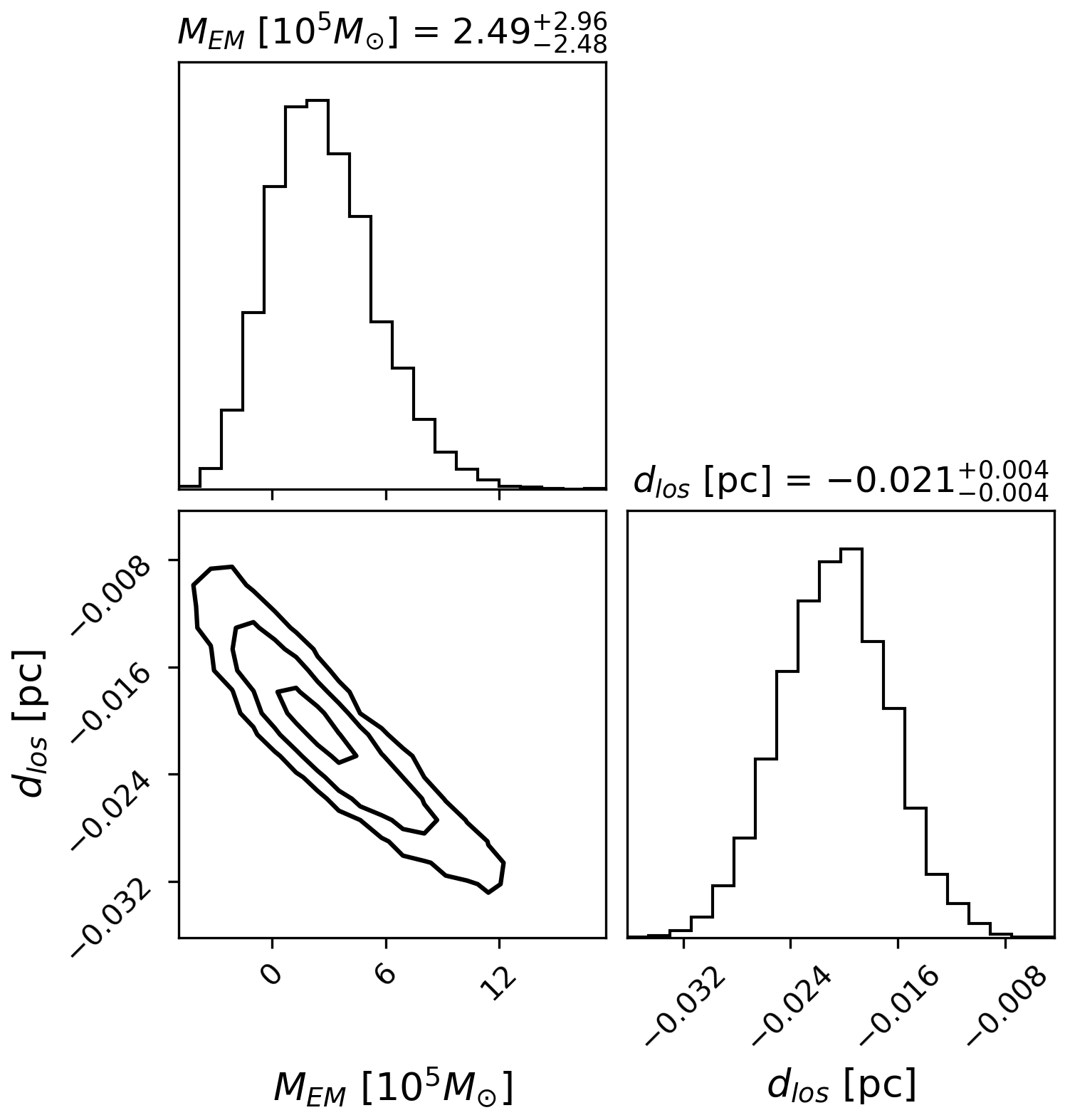}
\includegraphics[width=0.55\textwidth]{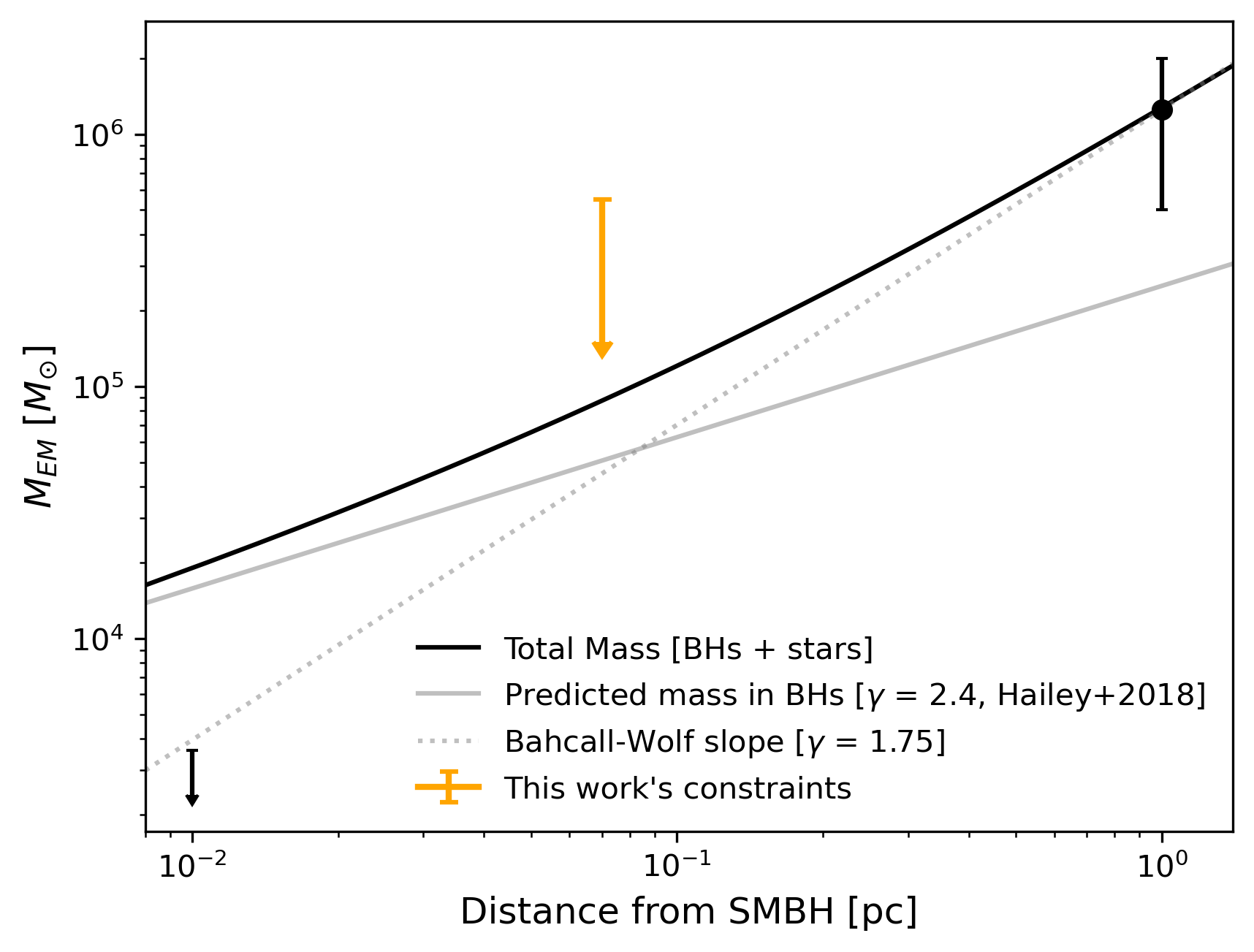}
\caption{(\textit{Left}) Comparison of $d_{los}$ vs. extended mass, resulting from the sampling methodology described in section~\ref{sec:derived_parameters}. S1-13's accelerations imply an enclosed mass upper limit of $5.5 \times 10^{5}M_{\odot}$ marginalized over possible $d_{los}$. The large error on this result is driven primarily by the uncertainties in $a_{los}$. (\textit{Right}) Comparison of the upper limit on extended mass from S1-13's measurements (orange) with literature constraints. The constraint from \cite{GRAVITY_2024} is marked with a black arrow line, and is 1-$\sigma$ upper limit within S0-2's orbit at 0.01 pc, while the \citet{Schoedel_2009} measurement at 1 pc is marked with the black point. Overplotted are the enclosed mass components that likely contribute to the total mass distribution (the total implied mass is the black solid line which is the sum of both the solid grey and dotted grey lines). The BH distribution, which is shown in solid gray, is derived from \citealt{Hailey_2018} and the Bahcall-Wolf profile is plotted in dotted gray. All slopes are normalized to $1.25 \times 10^{6}M_{\odot}$ at 1 pc.}
\label{fig:em_implications}
\end{figure*}
We model S1-13's kinematics with polynomial fits. The astrometry relative to Sgr~A* -- $x(t)$ and $y(t)$ -- is fit with increasing polynomial orders from 1st (velocity only) to 2nd (acceleration). For the radial velocity dataset, we compare a flat 0th order polynomial model to a 1st order linear model, which allows for a Doppler acceleration. In all cases, the higher order model is deemed a better fit if the change in the Bayesian Information Criterion (BIC) is greater than 10 (e.g., \citealt{Schwarz_1978}).

The output kinematics from these polynomial fits are accelerations, velocities, and positions, all of which are defined at $t_{0} = 2018.2$\footnote{This is the error-weighted median time of the astrometric measurements and RVs.}. From the astrometry, we measure S1-13's velocity in both $x$ and $y$ ($v_{x,0}$ and $v_{y,0}$) along with its projected position ($x_{0}$ and $y_{0}$). Because the acceleration vector should point inwards towards Sgr~A*, the astrometric accelerations ($a_{x,0}$ and $a_{y,0}$) are translated into the radial ($a_{r}$) and tangential components ($a_{t}$); in a spherically symmetric potential, there should be no significant $a_{t}$. As a note, all fitted astrometric terms are reported in their measurement units (angular), as the distance to the SMBH, $R_{0}$, is required to convert into physical units. For S1-13's radial velocities, we measure a Doppler acceleration, $a_{los}$, along with the line of sight velocity at the reference time, $V_{los,0}$.

\subsection{Deriving physical quantities from measured kinematics} \label{sec:derived_parameters}
A measured $a_{r}$ provides the magnitude of the line of sight distance from the black hole, $|d_{los}|$,

\begin{equation}
a_{r} = \frac{-G{M_{tot}}r_{2D}}{(d_{los}^{2} + {r^{2}_{2D}})^{3/2}}
\label{eq:a_rho}
\end{equation}
where G is the gravitational constant, $M_{tot}$ is the enclosed mass within the orbit, which is the sum of the SMBH mass and any extra enclosed extended mass ($M_{tot} = M_{BH} + M_{EM}$), and $r_{2D}$ is the projected distance from the black hole in the plane of the sky, defined as the quadratic sum of $x_{0}$ and $y_{0}$.

An acceleration along the line of sight direction ($a_{los}$) also relates to $d_{los}$ and will either be positive or negative depending on the line of sight distance: 
\begin{equation}
a_{los} = \frac{-G{M_{tot}}d_{los}}{({d^{2}_{los}} + {r^2_{2D}})^{3/2}}.
\label{eq:a_z}
\end{equation}
A measured $a_{r}$ and $a_{los}$ can constrain both $d_{los}$ and $M_{tot}$ within the star's 3D distance, $r_{3D}$, without any assumptions on the underlying mass distribution (other than that it is spherically symmetric\footnote{As a note, this approximation only is correct in the limit of low phase coverage, which is the case here.}). If we assume the $M_{BH}$ is given by S0-2's measurements -- i.e., those presented in Ghez et al. 2026 (submitted) -- this leads to a constraint on $M_{EM}$.

The implied $M_{tot}$ impacts the local escape velocity, $v_{esc}$. Put together with S1-13's kinematics and measured $r_{3D}$, this informs us about the star's trajectory. The escape velocity is given by,
\begin{equation}
v_{esc} = \sqrt\frac{2G(M_{BH} + M_{EM})}{r_{3D}}.
\label{eq:v_esc}
\end{equation}
If S1-13's total 3D velocity ($v_{tot}$) is greater than $v_{esc}$, then it is locally unbound from the $M_{BH} + M_{EM}$ potential and have a velocity far from the SMBH ($v_{excess}$) of,
\begin{equation}
v_{excess} = \sqrt{v_{tot}^2 - v_{esc}^2}.
\label{eq:v_excess}
\end{equation}
This assumes no additional mass contribution beyond the current $r_{3D}$. As a note, being locally unbound from the $M_{BH} + M_{EM}$ potential does not necessarily mean this star will escape the galaxy due to the larger interior mass from other components.

Deriving $M_{EM}$, $r_{3D}$ and other parameters from the above equations, however, is non-trivial. This is because the astrometric measurements are in angular units and the black hole parameters -- $M_{BH}$ and $R_{0}$ -- are correlated (e.g., \citealt{Gillessen_2017}). To propagate correlations and uncertainties correctly, we use a Monte Carlo (MC) setup. For this, we sample from both the joint distribution of $M_{BH}$ and $R_0$ presented in Ghez et al. 2026 (3-star joint fit, GR-only model) and from S1-13's kinematic parameters. As a note, in this work $M_{BH}[10^{6}M_{\odot}] = 4.23 \pm 0.04$ and $R_{0} = 8.2 \pm 0.04$ kpc, , with a strong positive correlation between their posterior distributions (Pearson correlation = 0.94). We assume the kinematic parameters are normally distributed according to their fit error ($r_{2D}$, $v_{x,0}$, $v_{y,0}$, $a_{r}$, $a_{los}$, and $v_{los,0}$). These samples are then used in Equations \ref{eq:a_rho}, \ref{eq:a_z}, \ref{eq:v_esc}, and \ref{eq:v_excess} to derive parameters of interest (e.g., $r_{3D}$, $M_{EM}$, $v_{esc}$). We repeat this sampling process 5000 times to estimate parameter distributions and errors. As in Ghez et al. 2026 (submitted), $M_{EM}$ is allowed to be negative in order to fully explore the parameter space.

\section{Results} \label{sec:results}
For S1-13, we measure significant accelerations in the plane of the sky ($a_{x}$ and $a_{y}$) and along the line of sight ($a_{los}$) ($\Delta{BIC} >> 10$). These model fits are shown in Figure~\ref{fig:accelerations}. In the following subsections, we present the derived parameters. 

\subsection{S1-13 is a probe of extended mass}

From the measured accelerations (see Figure \ref{fig:accelerations}), we are able to constrain S1-13's 3D position following the procedure outlined in Section~\ref{sec:derived_parameters}. The resultant accelerations are $a_{r}=-4.4 \pm 0.1$~km/s/yr and $a_{los} = 1.49 \pm 0.29$~km/s/yr; there is no significant tangential acceleration component ($a_{t}/a_{t,err} << 1$). The accelerations together imply a line-of-sight distance at $t_{0}=2018.2$ that is behind the SMBH: $d_{los} = -0.021 \pm 0.004$ pc. Put together with $r_{2D} = 0.06$ pc, this results in an $r_{3D}$ of $0.065 \pm 0.002$ pc. This puts S1-13 as one of the farthest known and most significantly accelerating stars in both $a_{2D}$ and $a_{los}$.

S1-13 offers a constraint on the $M_{EM}$ within its $r_{3D}$. In the left panel of Figure \ref{fig:em_implications}, we show the extended mass, $M_{EM}$, which is correlated with the star's $d_{los}$. While \textit{just} consistent with zero at the $1\sigma$ level, our measurements imply an enclosed mass upper limit (68\% upper confidence interval) within S1-13's $r_{3D}$ of $M_{EM} = 5.5 \times 10^{5}$ $M_{\odot}$.  
\begin{figure}
\includegraphics[width=0.49\textwidth]{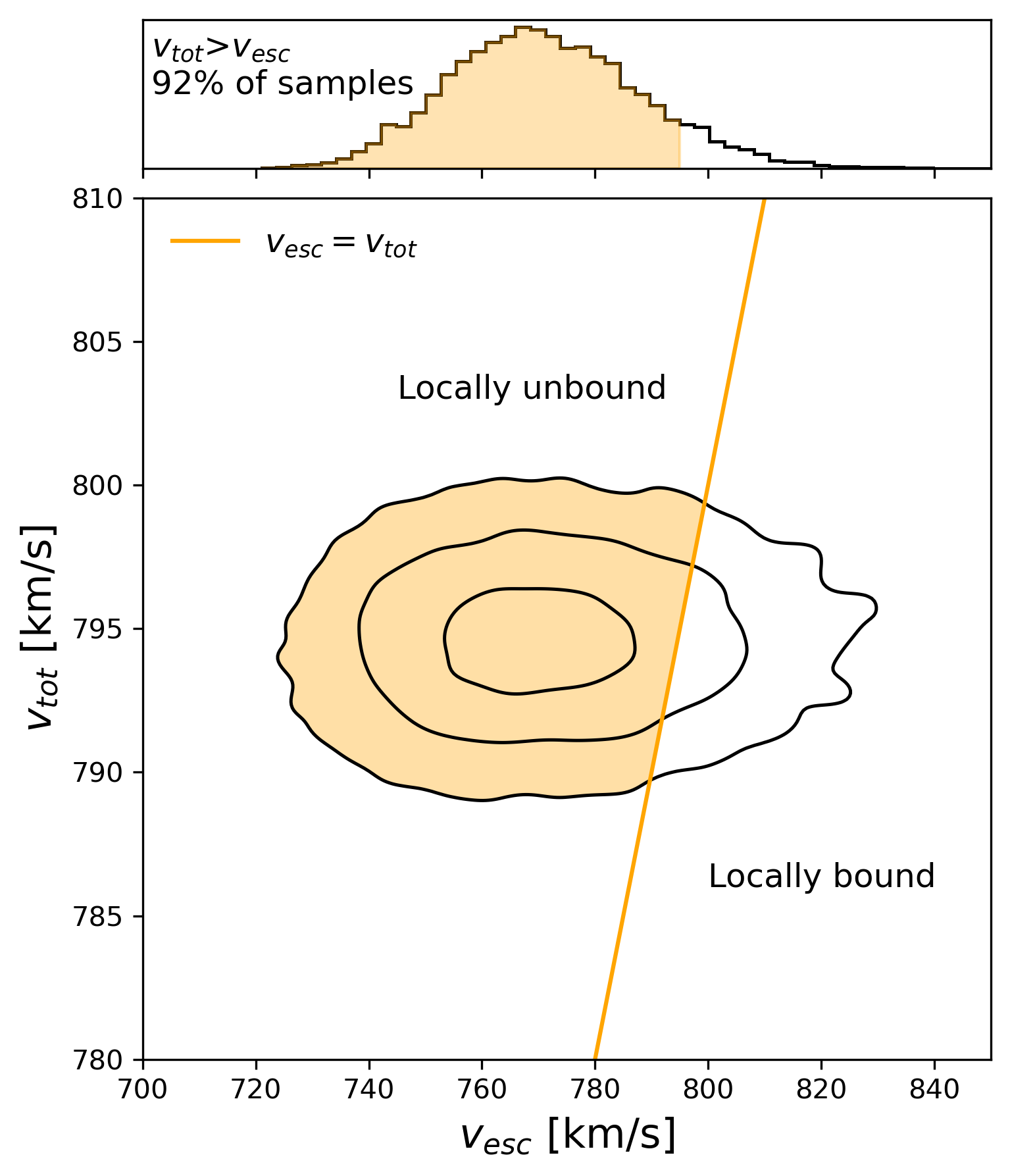}
\caption{$v_{tot}$ and $v_{esc}$ for the MC samples, where $v_{esc}$ is given by Equation \ref{eq:v_esc}. The orange line is the boundary where S1-13 would be locally bound ($v_{esc} = v_{tot}$). We find that 92\% of samples are locally unbound (see orange shaded region), meaning $v_{tot}>v_{esc}$. If the mass is limited to $M_{EM} < 5.5 \times 10^5~M_{\odot}$, 100\% of the MC samples are locally unbound.}
\label{fig:unbound_bound_vsEM}
\end{figure}

\subsection{S1-13 is likely locally unbound}

Based on the implied extended mass and S1-13's kinematics, S1-13 is locally unbound. S1-13 has a current total velocity, $v_{tot} = 794.6 \pm 1.8$ km/s. S1-13 will be locally unbound if its total velocity is greater than the local escape velocity, which depends on $M_{EM}$ (see Equation \ref{eq:v_esc}). In Figure \ref{fig:unbound_bound_vsEM}, we plot $v_{esc}$ and $v_{tot}$ for every MC sample. Around 92\% of all the MC samples are unbound, with 100\% being unbound if $M_{EM} < 5.5 \times 10^5~M_{\odot}$. Only if there is more than $7.5\times10^{5}~M_{\odot}$ is S1-13 highly likely to be bound. While this amount is not fully ruled out by our measurements, this amount is far larger than the upper limit discussed above. Therefore, S1-13 is likely on a locally hyperbolic orbit with a $v_{excess}$ greater than 150 km/s (68\% lower confidence limit).

\section{Discussion} \label{sec:discussion}
We measure the kinematics for S1-13 and find that it is both accelerating in proper motion and radial velocities. While this star is previously known to have a significant $a_{r}$ (e.g., \citealt{Gillessen_2017, Jia_2020}), the measured $a_{los}$ is newly reported. It is precisely this $a_{los}$ constraint that leads to implications for the $M_{EM}$ surrounding the black hole, which is discussed in Section \ref{sec:EM_implications}. Furthermore, because of the new acceleration constraints, we know S1-13 is likely to escape the reach of the central potential ($M_{BH} + M_{EM}$) on a hyperbolic orbit based on its measured total velocity and the implied escape velocity at its $r_{3D}$. While this star has been considered to be locally unbound in previous works (see \citealt{Trippe_2008, Gillessen_2017}, S111), it was only found unbound at the $\sim1\sigma$ level from the $M_{BH}$-only potential. From our measured kinematics and assuming the $M_{BH}$-only potential from Ghez et al. 2026 (submitted), the total velocity is $6\sigma$ above the local escape velocity and remains highly likely to be locally unbound \textit{even} when extended mass is considered, as discussed above. In Section \ref{sec:galpy} we integrate possible orbits using the larger GC potential in order to understand S1-13's dynamics and put limits on possible dynamical origins.

\subsection{Implications for extended mass within 0.1 pc of the SMBH} \label{sec:EM_implications}
We can put together our limit with other measurements of mass within the central parsec in order to understand how mass is distributed around the SMBH. From our measurements, S1-13's accelerations suggest an upper limit of $M_{EM} = 5.5\times10^5~M_{\odot}$ within 0.065 pc. Close to Sgr~A*, measurements from S0-2's orbit \cite{GRAVITY_2024} suggest there is very little mass -- less than $1200 M_{\odot}$ (68\% confidence upper limit) -- within 0.01 pc of the black hole; further out, within 1 pc, Jeans modeling of the cluster implies there is $\sim1.25 \times 10^{6} M_{\odot}$ of extended mass (e.g., \citealt{Schoedel_2009,Chatzopoulos_2015}). If there truly is this much mass (i.e. $>1\times10^{5}$) within 0.065 parsecs (S1-13's $r_{3D}$), a single power law \textit{cannot} describe the distribution of mass within the central parsec. These measurements are plotted in the right panel of Figure \ref{fig:em_implications}.

Other observations also suggest a break in the power law may be necessary. For one, the distribution of BH binaries is in slight tension with $M_{EM}$ measurements if a single slope is assumed. In \citealt{Hailey_2018}, they find a slope of $\gamma = 2.4 \pm 0.3$, with black holes contributing around $1 - 2\times 10^{5} M_{\odot}$ at 1 pc, which is 10-20\% of the mass at 1 pc. We plot the expected mass distribution within 1 pc in the right panel of Figure \ref{fig:em_implications} based on these measurements. While measurements from S0-2's orbit in \cite{GRAVITY_2024} are consistent with the projected prediction for a Bahcall-Wolf only slope (grey dotted line), propagated measurements from \cite{Hailey_2018} are in slight tension (grey solid line). 

A break in the power law within S1-13's $r_{3D}$ may not be unexpected: such a break has been used to explain the stellar populations (or lack thereof) within the central 0.1 pc. For instance, a ``bump" in the mass distribution is invoked by \citealt{Haas_2025} to explain the absence of massive stars within the S-star cluster (radii $<$ 0.04 pc). This ``bumped'' distribution results from repeated star formation events in stellar disks, leaving behind a population of stellar mass black holes within 0.1 pc. A high density of stellar-mass black holes ($> 2 \times 10^{8}$) will effectively ``grind'' down and remove all O-stars from the S-star region. In order to match observations of \citealt{GRAVITY_2024}, then the density must drop, creating a hole in the density profile. The upper limit from S1-13 is consistent with \citealt{Haas_2025}, which requires around $\sim10^{5}M_{\odot}$ of mass in stellar mass BHs to deplete the O-Stars.

While S1-13's current constraints are uncertain, our understanding of the extended mass enclosed within this radius is expected to greatly improve with upcoming instrumentation. HISPEC is an upcoming instrument at Keck (PI: M. Fitzgerald \& D. Mawet, see \citealt{Mawet_2019}) to be commissioned in summer 2027. HISPEC RV measurements are expected to reach errors of $\sim$ 0.01 km/s for bright old-type stars like S1-13. This is due both to its high spectral resolution and large spectral range (0.98 - 2.46 $\mu$m) which captures the CO bandheads. Such precision is impossible for young stars, because of their fast rotation, variable winds, and having fewer lines. Three HISPEC high-precision RVs taken within a year (R $\sim$ 100,000) are expected to reduce the statistical error on $a_{los}$ by nearly a factor of 20. While this is likely a overestimate due to not including possible systematics, HISPEC measurements are a powerful tool for measuring extended mass around Sgr A* and could allow us to detect $M_{EM}$ down to $5\times10^{4}~M_{\odot}$ with just S1-13's accelerations alone. The application to joint and multi-star modeling with S1-13 is left to future work.

\subsection{Dynamical origin of S1-13} \label{sec:galpy}

\begin{figure}[h!]
\includegraphics[width=0.45\textwidth]{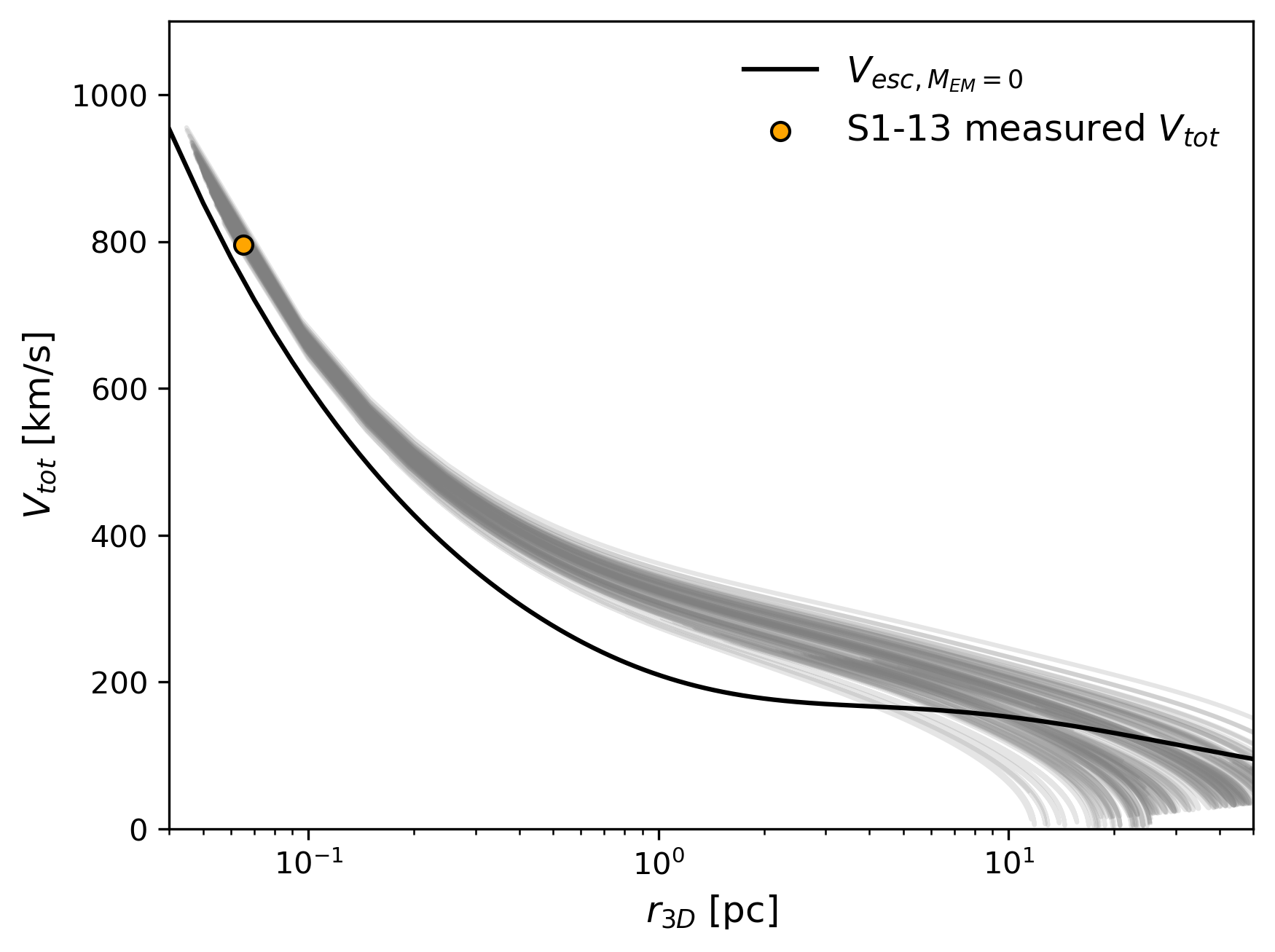}
\includegraphics[width=0.45\textwidth]{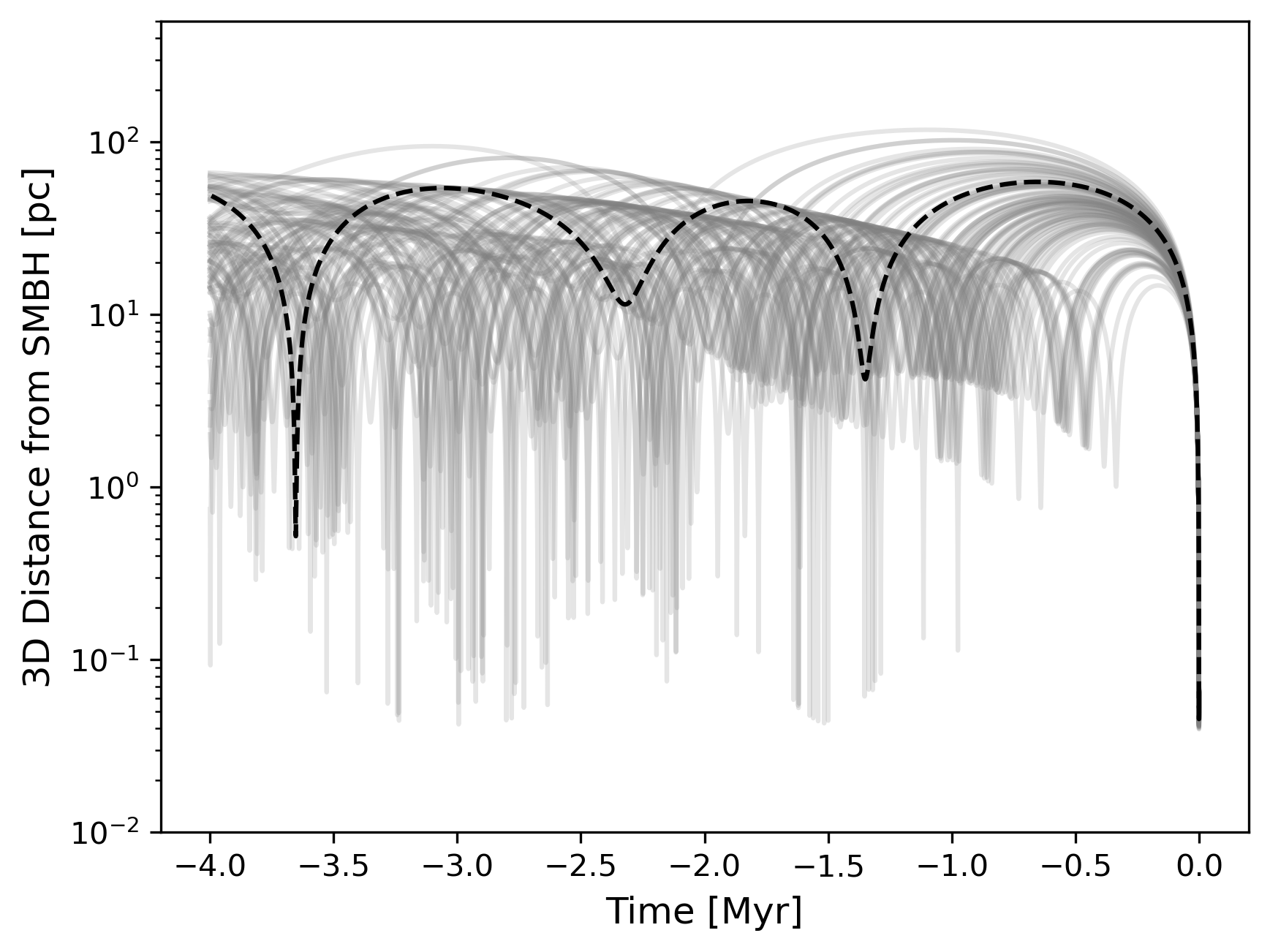}
\caption{(\textit{Top}) Plot of total velocity for a given $r_{3D}$. We show the $v_{tot}$ for S1-13 at each step of the orbit integration, where each grey line is a sample from the positional and velocity errors. The black line is $v_{esc}$ given the potential described in Section \ref{sec:galpy}, not including any $M_{EM}$ contribution. We plot the current $v_{tot}$ for S1-13 (orange marker), which lies 6$\sigma$ above $v_{esc}$. This section of the potential is dominated by the SMBH potential and its associated error. (\textit{Bottom}) Backwards orbit integration for 4 Myr starting with the current position and velocity at t=0. Grey lines account for sampling of the positional and velocity errors, while the dotted black line is the median value. S1-13 reaches a maximum apoapse of 100 pc and a periapsis around 0.045 pc.}
\label{fig:escape_vel}
\end{figure}

While S1-13 is locally unbound, it is not destined to escape the galaxy as a hyper-velocity star, becoming instead bound at larger radii due to the broader NSC potential. The escape velocity from the galaxy at the star's current position will be the quadratic sum of the escape velocity from the central potential ($v_{esc}$, see Equation \ref{eq:v_esc}), along with the escape speed from the broader galactic potential, $v_{galaxy}$. At this radius, $v_{galaxy}$ is on the order of 900 km/s (see \citealt{Brown_2015}); this results in a required speed around 1000 km/s to escape the galaxy, much higher than that measured for S1-13 (see Figure \ref{fig:escape_vel}).

To understand the orbit of S1-13 around the galaxy, we integrate backwards for 4 Myr using \texttt{galpy} (\citealt{Bovy_2015}) in the same setup as described in \cite{Hosek_2026}. As an overview, we model the GC with three contributions: the SMBH which dominates within 3 pc, an axisymmetric NSC which dominates from 3 to 20 pc, and the Nuclear Stellar Disk (NSD) which dominates beyond 30 pc. We consider the case with no extra extended mass contribution within 0.1 pc, as the density slope and amount are not well-constrained.\footnote{In the extreme case where we allow for more $M_{EM}$ in accordance with our upper limit ($5.5 \times 10^5~M_{\odot}$, distributed according to a Bahcall-Wolf cusp), this additional mass does not change the implied orbit significantly: this star will escape the central parsec, and reach an apoapse of at least 10 pc.} 

For S1-13, we know all 6 phase-space parameters -- 3 positions and 3 velocities -- from our astrometry relative to Sgr~A*, accelerations, and line of sight velocities. We convert these into Galactocentric coordinates which are relative to the galactic plane: (x', y', z') and ($v'_{x}$, $v'_{y}$, $v'_{z}$). To take into account the error on our measurements, for each orbit integration, we sample from (x', y', z') and ($v'_{x}$, $v'_{y}$, $v'_{z}$) according to its fit error. We repeat this process 100 times. The result of this process is shown with the gray curves in Figure \ref{fig:escape_vel}.

The orbit integration in the bottom panel of Figure \ref{fig:escape_vel} shows that this star, while locally unbound to the SMBH potential at its current position, is still bound to the galaxy, reaching a maximum apoapse distance between 10 and 100 pc. The most recent closest approach is much better constrained, with an $r_{3D} = 0.048 \pm 0.003$ pc. The resultant trajectory about the broader galactic potential (SMBH + NSC + NSD) is highly radial, pointing nearly directly at the SMBH.

Given its extreme orbit, it is likely that some dynamical interaction caused S1-13 to be placed on its current path. Our observation of S1-13 at its current location is an unlikely event given its orbit, and informs us about the rate of whatever process put it on this orbit. Of its near $\sim0.8$ Myr orbit, it only spends around 200 years within the central 0.1 pc: this amounts to around a $0.02\%$ chance to see S1-13 near its current location. To understand the underlying population that is required to reproduce our observation of S1-13, let us assume there are a number of stars, $N$, on similar orbits. The number of similar stars must be large enough to reproduce one observation of S1-13, given that most of these stars will be near their apoapse. Assuming we want exactly 1 star within 0.1 pc, the expected value is $E = N \times P$. This means there needs to be around $N=5000$ similar stars to reproduce one observable star having an orbit similar to that of S1-13 and located within 0.1 pc of the SMBH. Assuming the age of S1-13 is on the order of 1-10 Gyr, this requires around $5 \times 10^{-6}$ to $5 \times 10^{-7}$ events per year to reproduce this one observation.
In the following sections, we explore possible dynamical origins for S1-13's current orbit. Most of these scenarios favor and highlight a local GC origin.

\subsubsection{The Hills mechanism alone cannot explain S1-13's orbit}
A binary system that wanders too close to a SMBH can be ripped apart by tidal forces from the SMBH, ejecting one star while the other remains bound on a tight orbit. This is the process known as the Hills mechanism, and has often been used to explain the peculiar orbits of the young S-stars along with the hyper-velocity stars that appear to originate from the Galactic Center (\citealt{Hill_1988}, see review by \citealt{Brown_2015} and references therein).

If S1-13 is the ejected product of a binary disruption, it is most likely that this disruption occurred at its closest approach. In this section, we consider (1) the minimum binary separation required for disruption at 0.04 pc and (2) whether the excess velocity observed is consistent with the predicted ejection velocity from Hills. 

The Hills mechanism relates the minimum binary separation ($a_{bin}$) that will be ripped apart and depends on the disruption radius ($r_{disrupt}$), total binary mass ($m_{b}$), and the SMBH mass ($M_{BH} = 4.23 \times 10^6 M_{\odot}$) (e.g. \citealt{Brown_2015}):
\begin{equation}
a_{bin} \sim r_{disrupt}\left(\frac{m_b}{3M_{BH}}\right)^{1/3}.
\label{eq:hills}
\end{equation}
S1-13 is an M/K giant, having a mass around 1$M_{\odot}$. For the binary companion, we choose a mass motivated by \citealt{Sana_2012, Moe_2017}, who show a typical range from 0.1 to 1 for the binary mass ratio, $q$. The most probable companion for S1-13 would likely have a mass between 10 $M_{\odot}$ in the $q = 0.1$ case, and a mass of 1$M_{\odot}$ in the $q = 1$ case. This results in a binary separation $a_{bin}$ between 45 to 80 AU that will be disrupted at $r_{disrupt} = 0.04$ pc.

The velocity of S1-13 suggests that it is unlikely to be the product of binary ejection at 0.04 pc. The Hills mechanism predicts a specific ejection velocity (measured at infinity relative to the SMBH) that depends on the total mass of the binary pair and the binary radius (e.g. \citealt{Brown_2015}):
\begin{equation}
\begin{split}
    V_{SMBH,\inf} \sim 1,370~\mathrm{km/s}~\times \left(\frac{a_{bin}}{0.1~\mathrm{AU}}\right)^{-1/2}~\times\\\left(\frac{m_{b}}{M_{\odot}}\right)^{1/3}\times \left(\frac{M_{BH}}{4\times10^6M_{\odot}}\right)^{1/6}. 
\end{split}
\label{eq:hills_vel}
\end{equation}
The maximum ejection velocity is $v_{SMBH, \inf} \sim 110$ km/s at 0.04 pc (assuming $q=0.1$). S1-13's excess velocity, however, appears too large. Around 90\% of the unbound samples have a velocity larger than 110 km/s. In general, $v_{excess} > 150$ km/s (1-$\sigma$ lower limit) and this velocity increases for less extended mass. Therefore, S1-13's excess velocity is likely too high to be produced by a Hills disruption \textit{alone} at 0.04 pc.

Of course, it is possible for S1-13 to be the product of the Hills mechanism if other dynamical interactions occurred over its lifetime. One way to bring S1-13 closer to the SMBH is described in \cite{Penoyre_2025}. In this work, for axisymmetric potentials, it is shown that many stars will enter chaotic orbits, changing their periapse distance randomly. The minimum possible periapse distance is set by $l_{z'}$, the component of specific angular momentum along the symmetry axis, and is given by the following equation:
\begin{equation}
r_{peri, min} = \frac{|l_{z'}|^{2}}{2GM_{BH}}.
\label{eq:plunge}
\end{equation}
Here, z' is the Galactocentric axis perpendicular to the Galactic plane, which is the symmetry axis of the adopted potential. From our \texttt{galpy} \citep{Bovy_2015} orbital integrations, which assume the observables converted into Galactocentric coordinates, we compute $|l_{z'}| = 0.038 \pm 0.001\,\mathrm{km\,kpc\,s^{-1}}$. This results in an $r_{peri, min}$ is consistent with that of the last periapsis. For this reason, S1-13 could not have gotten closer to the SMBH if only the mechanism described in \cite{Penoyre_2025} is assumed.

\subsubsection{Possible dynamical origins for S1-13}
\paragraph{Close interactions near the SMBH}
Close interactions are expected to eject high-velocity stars, with a large fraction not having a large enough velocity to escape the galaxy. Stellar collisions and close-calls are expected to be highest around 0.1 pc and could be responsible for the depletion of red giants and massive stars closer to the black hole, and even an alternative origin path for S-stars aside from the Hills mechanism (e.g., \citealt{Dale_2009, Rose_2023} and review by \citealt{Alexander_2017}). \cite{Rose_2025} and \cite{Sand_2026} suggest that around 0.5-2\% of stars will be ejected from the SMBH sphere of influence on highly radial orbits within 10 Gyr due to the high density of stars, with a typical ejection velocity around 200 km/s, consistent with that observed for S1-13. This translates to a rate as high as $1 \times 10^{-5}$ ejections per year, but this is heavily dependent on assumptions regarding dissipation during the collisions (see \citealt{Rose_2025}). 

\paragraph{Ejection from Supernova}
While it is unlikely for a supernova (SN) explosion far from the GC to kick its companion into an extremely radial orbit like S1-13, SN in a binary system close to the SMBH can result in a kick that locally unbinds a star (e.g. \citealt{Yu_2003, Bortolas_2017, BMH_2022}). \cite{Zubovas_2013}, for instance, show that for stars formed within 0.1-0.5 pc of the SMBH, SN can eject stars from the local potential around $\sim$ 100-300 km/s; very rarely will a SN eject stars that are destined to escape the galaxy. For stars ejected at a similar speed as S1-13, the rate of this process could range from $5 \times 10^{-6}$ to $2 \times 10^{-7}$ per year, with the increased rate being driven by binary hardening. S1-13 could be the result of such a kick, given its escape velocity and the predicted production rate being similar. On one hand, this kick could happen soon after binary formation if a much more massive companion: a 10 $M_{\odot}$ star will go SN within $\sim$20 Myr, well before S1-13 enters the giant branch. While the SN could happen later in the binary lifetime (i.e. an equal mass companion), the survival of the binary depends heavily on evaporation: repeated interactions with the dense background will cause most binaries to widen and eventually dissociate (e.g. \citealt{Alexander_2017}).

\paragraph{Axisymmetric NSC potential as the origin for S1-13's orbit}
Although there are many explanations for a GC origin close to the SMBH, it is possible that S1-13 came from outside the central potential. For instance, \cite{Penoyre_2025} predicts that around 60\% of orbits from 10-100 pc will be chaotic due to the axisymmetric potential, and some may dive arbitrarily close to the SMBH. Typically, a star needs to make 10-100 orbits to enter a diving orbit ($\sim$ 10 - 100 Myr), and assuming a typical lifetime of around 1-10 Gyr and roughly 30\% of stars entering these orbits, this amounts to a rate of around $3\times10^{-3}$ to $3\times10^{-4}$ stars being continuously ejected on inward dives per year. While the specific flux and predicted snapshot density of these stars are not well known, this rough rate is orders of magnitude larger than that which is required to reproduce S1-13's. Further work is needed to better understand the predicted distribution for the NSC if this mechanism alone is to be linked to S1-13's unique orbit.

\section{Summary \& Conclusions}
In this paper, we report the discovery of accelerations in proper motion and radial velocity for S1-13, which makes it one of the \textit{farthest} out direct measurement of the mass distribution surrounding the SMBH. This work extends the radius over which we can directly measure the extended mass by a factor of $\sim$ 7 and allows for $5.5 \times 10^{5}~M_\odot$ within S1-13's $r_{3D}$. Upcoming instrumentation at Keck -- HISPEC -- will deliver high-precision RVS that will greatly improve our understanding of $M_{EM}$ with S1-13 alone. Furthermore, we show that this star is locally unbound and has likely undergone some dynamical interaction to be put on its extreme orbit. While the Hills mechanism is unlikely, we cannot distinguish between other origin channels (stellar collisions, supernova ejections, etc.). A better understanding of the population of stars like S1-13 within the Galactic Center environment is vital for understanding these processes and the unique dynamical environments of all nuclear star clusters. 

\section{Acknowledgments}
This work is supported by the Gordon E \& Betty I. Moore Foundation under award No. 11458 and the National Science Foundation under Grant No. 1909554. Additional funding was provided for individual researchers through the National Science Foundation Graduate Research Fellowship under Grant No. DGE-2034835 (Z.H.), the Lauren B. Leichtman and Arthur E. Levine Endowed Astronomy Chair (A.M.G.), the Brinson Prize Fellowship (M.H.), and the Howard and Astrid Preston Endowed Chair (S.N.).

We thank the anonymous referee for helpful comments that improved this work, and Jaroslav Haas for valuable discussions. We also thank the staff of the W. M. Keck Observatory for their assistance in obtaining the observations. The Observatory was made possible by the generous financial support of the W. M. Keck Foundation. Finally, we wish to recognize and acknowledge the very significant cultural role and reverence that the summit of Maunakea has always had within the indigenous Hawaiian community. We are most fortunate to have had the opportunity to conduct observations from this mountain.

\facility{Keck:II (NIRC2), Keck:I (OSIRIS), Gemini (NIFS)}
\bibliography{thebib}

@article{Wizinowich_2006,
	author = {Peter L. Wizinowich and David Le Mignant and Antonin H. Bouchez and Randy D. Campbell and Jason C. Y. Chin and Adam R. Contos and Marcos A. van Dam and Scott K. Hartman and Erik M. Johansson and Robert E. Lafon and Hilton Lewis and Paul J. Stomski and Douglas M. Summers and Curtis G. Brown and Pamela M. Danforth and Claire E. Max and Deanna M. Pennington},
	doi = {10.1086/499290},
	journal = {Publications of the Astronomical Society of the Pacific},
	month = {feb},
	number = {840},
	pages = {297},
	publisher = {The University of Chicago Press},
	title = {The W. M. Keck Observatory Laser Guide Star Adaptive Optics System: Overview},
	url = {https://dx.doi.org/10.1086/499290},
	volume = {118},
	year = {2006}}

@article{Diolaiti_2000,
  author    = {{Diolaiti}, E. and {Bendinelli}, O. and {Bonaccini}, D. and {Close}, L. and {Currie}, D. and {Parmeggiani}, G.},
  title     = {{Analysis of isoplanatic high resolution stellar fields by the StarFinder code}},
  journal   = {Astronomy and Astrophysics Supplement Series},
  year      = {2000},
  month     = dec,
  volume    = {147},
  pages     = {335--346},
  doi       = {10.1051/aas:2000305},
  archivePrefix = {arXiv},
  eprint    = {astro-ph/0009177},
  adsurl    = {https://harvard.edu}
}

@article{Terry_2023,
	author = {Sean K. Terry and Jessica R. Lu and Paolo Turri and Anna Ciurlo and Abhimat K. Gautam and Tuan Do and Michael P. Fitzgerald and Andrea M. Ghez and Matthew W. Hosek Jr. and Gunther Witzel},
	doi = {10.1117/1.JATIS.9.1.018003},
	journal = {Journal of Astronomical Telescopes, Instruments, and Systems},
	number = {1},
	pages = {018003},
	publisher = {SPIE},
	title = {{AIROPA IV: Validating point spread function reconstruction on various science cases}},
	url = {https://doi.org/10.1117/1.JATIS.9.1.018003},
	volume = {9},
	year = {2023}}

@inproceedings{Witzel_2016,
	author = {Gunther Witzel and Jessica R. Lu and Andrea M. Ghez and Gregory D. Martinez and Michael P. Fitzgerald and Matthew Britton and Breann N. Sitarski and Tuan Do and Randall D. Campbell and Maxwell Service and Keith Matthews and Mark R. Morris and E. E. Becklin and Peter L. Wizinowich and Sam Ragland and Greg Doppmann and Chris Neyman and James Lyke and Marc Kassis and Luca Rizzi and Scott Lilley and Rachel Rampy},
	booktitle = {Adaptive Optics Systems V},
	doi = {10.1117/12.2233872},
	editor = {Enrico Marchetti and Laird M. Close and Jean-Pierre V{\'e}ran},
	organization = {International Society for Optics and Photonics},
	pages = {99091O},
	publisher = {SPIE},
	title = {{The AIROPA software package: milestones for testing general relativity in the strong gravity regime with AO}},
	url = {https://doi.org/10.1117/12.2233872},
	volume = {9909},
	year = {2016}}

@article{vanDam_2006,
    author = {Marcos A. van Dam and Antonin H. Bouchez and David Le Mignant and Erik M. Johansson and Peter L. Wizinowich and Randy D. Campbell and Jason C. Y. Chin and Scott K. Hartman and Robert E. Lafon and Paul J. Stomski and Douglas M. Summers},
    doi = {10.1086/499498},
    url = {https://dx.doi.org/10.1086/499498},
    year = {2006},
    month = {feb},
    publisher = {The University of Chicago Press},
    volume = {118},
    number = {840},
    pages = {310},
    title = {The W. M. Keck Observatory Laser Guide Star Adaptive Optics System: Performance Characterization},
    journal = {Publications of the Astronomical Society of the Pacific}}

@article{Sakai_2026,
      title={A New Astrometric Reference Frame for Measuring Precession of Stellar Orbits Around the Supermassive Black Hole at the Galactic Center: Leveraging the Strengths of W. M. Keck Observatory Adaptive Optics, Hubble Space Telescope, and GAIA}, 
      author={Shoko Sakai and Maxwell A. Kroft and Asad Ukani and Andrea Ghez and Matthew W. Hosek Jr. and Rebecca Lewis-Merrill and Tuan Do and Zhuo Chen and Abhimat Gautam and Zoe Haggard and Kelly Kosmo-O'Neil and Gregory Martinez and Jessica Lu and Eric Becklin and Mark R. Morris and Keith Matthews},
      year={2026},
      eprint={2612.27396},
      archivePrefix={arXiv},
      journal = {\apj},
      primaryClass={astro-ph.GA},
      url={https://arxiv.org/abs/2612.27396}, 
}

@article{Do_2009,
       author = {{Do}, T. and {Ghez}, A.~M. and {Morris}, M.~R. and {Lu}, J.~R. and {Matthews}, K. and {Yelda}, S. and {Larkin}, J.},
        title = "{High Angular Resolution Integral-Field Spectroscopy of the Galaxy's Nuclear Cluster: A Missing Stellar Cusp?}",
      journal = {\apj},
         year = 2009,
        month = oct,
       volume = {703},
       number = {2},
        pages = {1323-1337},
          doi = {10.1088/0004-637X/703/2/1323},
archivePrefix = {arXiv},
       eprint = {0908.0311},
 primaryClass = {astro-ph.GA},
       adsurl = {https://ui.adsabs.harvard.edu/abs/2009ApJ...703.1323D}
}

@ARTICLE{Do_2019,
       author = {{Do}, Tuan and {Hees}, Aurelien and {Ghez}, Andrea and {Martinez}, Gregory D. and {Chu}, Devin S. and {Jia}, Siyao and {Sakai}, Shoko and {Lu}, Jessica R. and {Gautam}, Abhimat K. and {O'Neil}, Kelly Kosmo and {Becklin}, Eric E. and {Morris}, Mark R. and {Matthews}, Keith and {Nishiyama}, Shogo and {Campbell}, Randy and {Chappell}, Samantha and {Chen}, Zhuo and {Ciurlo}, Anna and {Dehghanfar}, Arezu and {Gallego-Cano}, Eulalia and {Kerzendorf}, Wolfgang E. and {Lyke}, James E. and {Naoz}, Smadar and {Saida}, Hiromi and {Sch{\"o}del}, Rainer and {Takahashi}, Masaaki and {Takamori}, Yohsuke and {Witzel}, Gunther and {Wizinowich}, Peter},
        title = "{Relativistic redshift of the star S0-2 orbiting the Galactic Center supermassive black hole}",
      journal = {Science},
         year = 2019,
        month = aug,
       volume = {365},
       number = {6454},
        pages = {664-668},
          doi = {10.1126/science.aav8137},
archivePrefix = {arXiv},
       eprint = {1907.10731},
 primaryClass = {astro-ph.GA},
       adsurl = {https://ui.adsabs.harvard.edu/abs/2019Sci...365..664D}
}

@article{Chu_2023,
   title={Evidence of a Decreased Binary Fraction for Massive Stars within 20 milliparsecs of the Supermassive Black Hole at the Galactic Center},
   volume={948},
   ISSN={1538-4357},
   url={http://dx.doi.org/10.3847/1538-4357/acc93e},
   DOI={10.3847/1538-4357/acc93e},
   number={2},
   journal={The Astrophysical Journal},
   publisher={American Astronomical Society},
   author={Chu, Devin S. and Do, Tuan and Ghez, Andrea and Gautam, Abhimat K. and Ciurlo, Anna and O’neil, Kelly Kosmo and Hosek, Matthew W. and Hees, Aurélien and Naoz, Smadar and Sakai, Shoko and Lu, Jessica R. and Chen 陈, Zhuo 卓 and Bentley, Rory O. and Becklin, Eric E. and Matthews, Keith},
   year={2023},
   month=May, pages={94} }

@software{Starkit_2015,
       author = {{Kerzendorf}, Wolfgang and {Do}, Tuan},
        title = "{starkit: First real release}",
         year = 2015,
        month = aug,
          doi = {10.5281/zenodo.28016},
    publisher = {Zenodo},
       adsurl = {https://ui.adsabs.harvard.edu/abs/2015zndo.....28016K}
}

@article{Larkin_2006,
title = {OSIRIS: A diffraction limited integral field spectrograph for Keck},
journal = {New Astronomy Reviews},
volume = {50},
number = {4},
pages = {362-364},
year = {2006},
note = {Integral Field Spectroscopy: Techniques and Data Production},
issn = {1387-6473},
doi = {https://doi.org/10.1016/j.newar.2006.02.005},
url = {https://www.sciencedirect.com/science/article/pii/S138764730600025X},
author = {James Larkin and Matthew Barczys and Alfred Krabbe and Sean Adkins and Ted Aliado and Paola Amico and George Brims and Randy Campbell and John Canfield and Thomas Gasaway and Allan Honey and Christof Iserlohe and Chris Johnson and Evan Kress and David LaFreniere and Ken Magnone and Nick Magnone and Michael McElwain and Juleen Moon and Andreas Quirrenbach and Gunnar Skulason and Inseok Song and Michael Spencer and Jason Weiss and Shelley Wright}
}

@article{Bohlin_2017,
       author = {{Bohlin}, Ralph C. and {M{\'e}sz{\'a}ros}, Szabolcs and {Fleming}, Scott W. and {Gordon}, Karl D. and {Koekemoer}, Anton M. and {Kov{\'a}cs}, J{\'o}zsef},
        title = "{A New Stellar Atmosphere Grid and Comparisons with HST/STIS CALSPEC Flux Distributions}",
      journal = {\aj},
         year = 2017,
        month = may,
       volume = {153},
       number = {5},
          eid = {234},
        pages = {234},
          doi = {10.3847/1538-3881/aa6ba9},
archivePrefix = {arXiv},
       eprint = {1704.00653},
 primaryClass = {astro-ph.SR},
       adsurl = {https://ui.adsabs.harvard.edu/abs/2017AJ....153..234B}
}

@ARTICLE{Do_2018,
       author = {{Do}, Tuan and {Kerzendorf}, Wolfgang and {Konopacky}, Quinn and {Marcinik}, Joseph M. and {Ghez}, Andrea and {Lu}, Jessica R. and {Morris}, Mark R.},
        title = "{Super-solar Metallicity Stars in the Galactic Center Nuclear Star Cluster: Unusual Sc, V, and Y Abundances}",
      journal = {\apjl},
         year = 2018,
        month = mar,
       volume = {855},
       number = {1},
          eid = {L5},
        pages = {L5},
          doi = {10.3847/2041-8213/aaaec3},
archivePrefix = {arXiv},
       eprint = {1802.08270},
 primaryClass = {astro-ph.GA},
       adsurl = {https://ui.adsabs.harvard.edu/abs/2018ApJ...855L...5D}
}

@article{Schoedel_2009,
   title={The nuclear star cluster of the Milky Way: proper motions and mass},
   volume={502},
   ISSN={1432-0746},
   url={http://dx.doi.org/10.1051/0004-6361/200810922},
   DOI={10.1051/0004-6361/200810922},
   number={1},
   journal={Astronomy and Astrophysics},
   publisher={EDP Sciences},
   author={Schödel, R. and Merritt, D. and Eckart, A.},
   year={2009},
   month=Mar, pages={91–111} }

@article{Chatzopoulos_2015,
       author = {{Chatzopoulos}, S. and {Fritz}, T.~K. and {Gerhard}, O. and {Gillessen}, S. and {Wegg}, C. and {Genzel}, R. and {Pfuhl}, O.},
        title = "{The old nuclear star cluster in the Milky Way: dynamics, mass, statistical parallax, and black hole mass}",
      journal = {\mnras},
         year = 2015,
        month = feb,
       volume = {447},
       number = {1},
        pages = {948-968},
          doi = {10.1093/mnras/stu2452},
archivePrefix = {arXiv},
       eprint = {1403.5266},
 primaryClass = {astro-ph.GA},
       adsurl = {https://ui.adsabs.harvard.edu/abs/2015MNRAS.447..948C}
}

@article{Schoedel_2020,
       author = {{Sch{\"o}del}, R. and {Nogueras-Lara}, F. and {Gallego-Cano}, E. and {Shahzamanian}, B. and {Gallego-Calvente}, A.~T. and {Gardini}, A.},
        title = "{The Milky Way's nuclear star cluster: Old, metal-rich, and cuspy. Structure and star formation history from deep imaging}",
      journal = {\aap},
         year = 2020,
        month = sep,
       volume = {641},
          eid = {A102},
        pages = {A102},
          doi = {10.1051/0004-6361/201936688},
archivePrefix = {arXiv},
       eprint = {2007.15950},
 primaryClass = {astro-ph.GA},
       adsurl = {https://ui.adsabs.harvard.edu/abs/2020A&A...641A.102S}
}

@ARTICLE{Gallego-Cano_2020,
       author = {{Gallego-Cano}, E. and {Sch{\"o}del}, R. and {Nogueras-Lara}, F. and {Dong}, H. and {Shahzamanian}, B. and {Fritz}, T.~K. and {Gallego-Calvente}, A.~T. and {Neumayer}, N.},
        title = "{New constraints on the structure of the nuclear stellar cluster of the Milky Way from star counts and MIR imaging}",
      journal = {\aap},
         year = 2020,
        month = feb,
       volume = {634},
          eid = {A71},
        pages = {A71},
          doi = {10.1051/0004-6361/201935303},
archivePrefix = {arXiv},
       eprint = {2001.08182},
 primaryClass = {astro-ph.GA},
       adsurl = {https://ui.adsabs.harvard.edu/abs/2020A&A...634A..71G}
}

@article{Peebles_1972,
       author = {{Peebles}, P.~J.~E.},
        title = "{Star Distribution Near a Collapsed Object}",
      journal = {\apj},
         year = 1972,
        month = dec,
       volume = {178},
        pages = {371-376},
          doi = {10.1086/151797},
       adsurl = {https://ui.adsabs.harvard.edu/abs/1972ApJ...178..371P}
}

@article{Fragione_2018,
       author = {{Fragione}, Giacomo and {Sari}, Re'em},
        title = "{Steeper Stellar Cusps in Galactic Centers from Binary Disruption}",
      journal = {\apj},
         year = 2018,
        month = jan,
       volume = {852},
       number = {1},
          eid = {51},
        pages = {51},
          doi = {10.3847/1538-4357/aaa0d7},
archivePrefix = {arXiv},
       eprint = {1712.03242},
 primaryClass = {astro-ph.GA},
       adsurl = {https://ui.adsabs.harvard.edu/abs/2018ApJ...852...51F}
}

@article{Bahcall_1977,
       author = {{Bahcall}, J.~N. and {Wolf}, R.~A.},
        title = "{The star distribution around a massive black hole in a globular cluster. II. Unequal star masses.}",
      journal = {\apj},
         year = 1977,
        month = sep,
       volume = {216},
        pages = {883-907},
          doi = {10.1086/155534},
       adsurl = {https://ui.adsabs.harvard.edu/abs/1977ApJ...216..883B}
}

@article{Alexander_2009,
   title={STRONG MASS SEGREGATION AROUND A MASSIVE BLACK HOLE},
   volume={697},
   ISSN={1538-4357},
   url={http://dx.doi.org/10.1088/0004-637X/697/2/1861},
   DOI={10.1088/0004-637x/697/2/1861},
   number={2},
   journal={The Astrophysical Journal},
   publisher={American Astronomical Society},
   author={Alexander, Tal and Hopman, Clovis},
   year={2009},
   month=May, pages={1861–1869} }

@article{Hailey_2018,
       author = {{Hailey}, Charles J. and {Mori}, Kaya and {Bauer}, Franz E. and {Berkowitz}, Michael E. and {Hong}, Jaesub and {Hord}, Benjamin J.},
        title = "{A density cusp of quiescent X-ray binaries in the central parsec of the Galaxy}",
      journal = {\nat},
         year = 2018,
        month = apr,
       volume = {556},
       number = {7699},
        pages = {70-73},
          doi = {10.1038/nature25029},
       adsurl = {https://ui.adsabs.harvard.edu/abs/2018Natur.556...70H}
}

@ARTICLE{GRAVITY_2024,
       author = {{The GRAVITY Collaboration} and {El Dayem}, Karim Abd and {Abuter}, Roberto and {Aimar}, Nicolas and {Amaro Seoane}, Pau and {Amorim}, Antonio and {Beck}, Julie and {Berger}, Jean Philippe and {Bonnet}, Henri and {Bourdarot}, Guillaume and {Brandner}, Wolfgang and {Cardoso}, Vitor and {Capuzzo Dolcetta}, Roberto and {Cl{\'e}net}, Yann and {Davies}, Ric and {de Zeeuw}, Tim and {Drescher}, Antonia and {Eckart}, Andreas and {Eisenhauer}, Frank and {Feuchtgruber}, Helmut and {Finger}, Gert and {F{\"o}rster Schreiber}, Natascha M. and {Foschi}, Arianna and {Gao}, Feng and {Garcia}, Paulo and {Gendron}, Eric and {Genzel}, Reinhard and {Gillessen}, Stefan and {Hartl}, Michael and {Haubois}, Xavier and {Haussman}, Frank and {Hei{\ss}el}, Gernot and {Hennig}, Thomas and {Hippler}, Stefan and {Horrobin}, Matthew and {Jochum}, Lieselotte and {Jocou}, Laurent and {Kaufer}, Andreas and {Kervella}, Pierre and {Lacour}, Sylvestre and {Lapeyr{\`e}re}, Vincent and {Le Bouquin}, Jean B. and {L{\'e}na}, Pierre and {Lutz}, Dieter and {Mang}, Felix and {More}, Nikhil and {Ott}, Thomas and {Paumard}, Thibaut and {Perraut}, Karine and {Perrin}, Guy and {Pfuhl}, Oliver and {Rabien}, Sebastien and {Ribeiro}, Diogo C. and {Sadun Bordoni}, Matteo and {Scheithauer}, Silvia and {Shangguan}, Jinyi and {Shimizu}, Taro and {Stadler}, Julia and {Straub}, Odele and {Straubmeier}, Christian and {Sturm}, Eckhard and {Tacconi}, Linda J. and {Urso}, Irene and {Vincent}, Frederic and {Von Fellenberg}, Sebastiano D. and {Widmann}, Felix and {Wieprecht}, Ekkehard and {Woillez}, Julien and {Zhang}, Fupeng},
        title = "{Improving constraints on the extended mass distribution in the Galactic Center with stellar orbits}",
      journal = {arXiv e-prints},
         year = 2024,
        month = sep,
          eid = {arXiv:2409.12261},
        pages = {arXiv:2409.12261},
          doi = {10.48550/arXiv.2409.12261},
archivePrefix = {arXiv},
       eprint = {2409.12261},
 primaryClass = {astro-ph.GA},
       adsurl = {https://ui.adsabs.harvard.edu/abs/2024arXiv240912261T}
}

@article{BMH_2022,
       author = {{Hoang}, Bao-Minh and {Naoz}, Smadar and {Sloneker}, Melodie},
        title = "{Binary Natal Kicks in the Galactic Center: X-Ray Binaries, Hypervelocity Stars, and Gravitational Waves}",
      journal = {\apj},
         year = 2022,
        month = jul,
       volume = {934},
       number = {1},
          eid = {54},
        pages = {54},
          doi = {10.3847/1538-4357/ac7787},
archivePrefix = {arXiv},
       eprint = {2204.03661},
 primaryClass = {astro-ph.HE},
       adsurl = {https://ui.adsabs.harvard.edu/abs/2022ApJ...934...54H}
}

@ARTICLE{Haas_2025,
       author = {{Haas}, J. and {Kroupa}, P. and {{\v{S}}ubr}, L. and {Singhal}, M.},
        title = "{The star grinder in the Galactic centre: Uncovering the highly compact central stellar-mass black hole cluster}",
      journal = {\aap},
         year = 2025,
        month = mar,
       volume = {695},
          eid = {L19},
        pages = {L19},
          doi = {10.1051/0004-6361/202453324},
archivePrefix = {arXiv},
       eprint = {2503.15598},
 primaryClass = {astro-ph.GA},
       adsurl = {https://ui.adsabs.harvard.edu/abs/2025A&A...695L..19H}
}

@INPROCEEDINGS{Mawet_2019,
       author = {{Mawet}, Dimitri and {Fitzgerald}, Michael and {Konopacky}, Quinn and {Beichman}, Charles and {Jovanovic}, Nemanja and {Dekany}, Richard and {Hover}, David and {Chisholm}, Eric and {Ciardi}, David and {Artigau}, {\'E}tienne and et al.},
        title = "{High-resolution Infrared Spectrograph for Exoplanet Characterization with the Keck and Thirty Meter Telescopes}",
    booktitle = {Bulletin of the American Astronomical Society},
         year = 2019,
       volume = {51},
        month = sep,
    publisher = {AIP},
          eid = {134},
        pages = {134},
          doi = {10.48550/arXiv.1908.03623},
archivePrefix = {arXiv},
       eprint = {1908.03623},
 primaryClass = {astro-ph.IM},
       adsurl = {https://ui.adsabs.harvard.edu/abs/2019BAAS...51g.134M}
}

@ARTICLE{Hosek_2026,
       author = {{Hosek}, Jr., Matthew W. and {Do}, Tuan and {Naoz}, Smadar and {Rose}, Sanaea C. and {Martinez}, Gregory D. and {Ghez}, Andrea M. and {Lewis-Merrill}, Rebecca and {Lu}, Jessica R. and {Sakai}, Shoko and {Anderson}, Jay},
        title = "{IRS 9: The Case for a Dynamically Ejected Star from the Galactic Center}",
      journal = {\apjl},
         year = 2026,
        month = mar,
       volume = {999},
       number = {2},
          eid = {L34},
        pages = {L34},
          doi = {10.3847/2041-8213/ae4740},
archivePrefix = {arXiv},
       eprint = {2602.02666},
 primaryClass = {astro-ph.GA},
       adsurl = {https://ui.adsabs.harvard.edu/abs/2026ApJ...999L..34H}
}

@ARTICLE{Bovy_2015,
       author = {{Bovy}, Jo},
        title = "{galpy: A python Library for Galactic Dynamics}",
      journal = {\apjs},
         year = 2015,
        month = feb,
       volume = {216},
       number = {2},
          eid = {29},
        pages = {29},
          doi = {10.1088/0067-0049/216/2/29},
archivePrefix = {arXiv},
       eprint = {1412.3451},
 primaryClass = {astro-ph.GA},
       adsurl = {https://ui.adsabs.harvard.edu/abs/2015ApJS..216...29B}
}

@ARTICLE{Hill_1988,
       author = {{Hills}, J.~G.},
        title = "{Hyper-velocity and tidal stars from binaries disrupted by a massive Galactic black hole}",
      journal = {\nat},
         year = 1988,
        month = feb,
       volume = {331},
       number = {6158},
        pages = {687-689},
          doi = {10.1038/331687a0},
       adsurl = {https://ui.adsabs.harvard.edu/abs/1988Natur.331..687H}
}

@ARTICLE{Brown_2015,
       author = {{Brown}, Warren R.},
        title = "{Hypervelocity Stars}",
      journal = {\araa},
         year = 2015,
        month = aug,
       volume = {53},
        pages = {15-49},
          doi = {10.1146/annurev-astro-082214-122230},
       adsurl = {https://ui.adsabs.harvard.edu/abs/2015ARA&A..53...15B}
}

@ARTICLE{Moe_2017,
       author = {{Moe}, Maxwell and {Di Stefano}, Rosanne},
        title = "{Mind Your Ps and Qs: The Interrelation between Period (P) and Mass-ratio (Q) Distributions of Binary Stars}",
      journal = {\apjs},
         year = 2017,
        month = jun,
       volume = {230},
       number = {2},
          eid = {15},
        pages = {15},
          doi = {10.3847/1538-4365/aa6fb6},
archivePrefix = {arXiv},
       eprint = {1606.05347},
 primaryClass = {astro-ph.SR},
       adsurl = {https://ui.adsabs.harvard.edu/abs/2017ApJS..230...15M}
}

@ARTICLE{Sana_2012,
       author = {{Sana}, H. and {de Mink}, S.~E. and {de Koter}, A. and {Langer}, N. and {Evans}, C.~J. and {Gieles}, M. and {Gosset}, E. and {Izzard}, R.~G. and {Le Bouquin}, J.-B. and {Schneider}, F.~R.~N.},
        title = "{Binary Interaction Dominates the Evolution of Massive Stars}",
      journal = {Science},
         year = 2012,
        month = jul,
       volume = {337},
       number = {6093},
        pages = {444},
          doi = {10.1126/science.1223344},
archivePrefix = {arXiv},
       eprint = {1207.6397},
 primaryClass = {astro-ph.SR},
       adsurl = {https://ui.adsabs.harvard.edu/abs/2012Sci...337..444S}
}

@ARTICLE{Penoyre_2025,
       author = {{Penoyre}, Zephyr and {Rossi}, Elena Maria and {Stone}, Nicholas C.},
        title = "{Disruptions of stars and binary systems on chaotic orbits in an axisymmetric Milky Way centre}",
      journal = {\mnras},
         year = 2025,
        month = sep,
       volume = {542},
       number = {1},
        pages = {322-349},
          doi = {10.1093/mnras/staf1237},
archivePrefix = {arXiv},
       eprint = {2505.06344},
 primaryClass = {astro-ph.GA},
       adsurl = {https://ui.adsabs.harvard.edu/abs/2025MNRAS.542..322P}
}

@ARTICLE{Sand_2026,
       author = {{Sand}, Tristan C. and {Rose}, Sanaea C. and {Gonz{\'a}lez Prieto}, Elena and {Lombardi}, Jr., James C. and {Gibson}, Charles F.~A. and {K{\i}ro{\u{g}}lu}, Fulya and {Kremer}, Kyle and {O'Connor}, Christopher E. and {Ramirez-Ruiz}, Enrico and {Rasio}, Frederic A. and et al.},
        title = "{Using Machine Learning to Model Stellar Collisions in our Galactic Center}",
      journal = {arXiv e-prints},
         year = 2026,
        month = sep,
          eid = {arXiv:2609.25318},
        pages = {arXiv:2609.25318},
          doi = {10.48550/arXiv.2609.25318},
archivePrefix = {arXiv},
       eprint = {2609.25318},
 primaryClass = {astro-ph.SR},
       adsurl = {https://ui.adsabs.harvard.edu/abs/2026arXiv260925318S}
}

@ARTICLE{Rose_2025,
       author = {{Rose}, Sanaea C. and {Mockler}, Brenna},
        title = "{On the Orbital Effects of Stellar Collisions in Galactic Nuclei: Tidal Disruption Events and Ejected Stars}",
      journal = {\apjl},
         year = 2025,
        month = jun,
       volume = {985},
       number = {2},
          eid = {L40},
        pages = {L40},
          doi = {10.3847/2041-8213/add266},
archivePrefix = {arXiv},
       eprint = {2412.00975},
 primaryClass = {astro-ph.GA},
       adsurl = {https://ui.adsabs.harvard.edu/abs/2025ApJ...985L..40R}
}

@ARTICLE{Yu_2003,
       author = {{Yu}, Qingjuan and {Tremaine}, Scott},
        title = "{Ejection of Hypervelocity Stars by the (Binary) Black Hole in the Galactic Center}",
      journal = {\apj},
         year = 2003,
        month = dec,
       volume = {599},
       number = {2},
        pages = {1129-1138},
          doi = {10.1086/379546},
archivePrefix = {arXiv},
       eprint = {astro-ph/0309084},
 primaryClass = {astro-ph},
       adsurl = {https://ui.adsabs.harvard.edu/abs/2003ApJ...599.1129Y}
}

@ARTICLE{Bortolas_2017,
       author = {{Bortolas}, Elisa and {Mapelli}, Michela and {Spera}, Mario},
        title = "{Supernova kicks and dynamics of compact remnants in the Galactic Centre}",
      journal = {\mnras},
         year = 2017,
        month = aug,
       volume = {469},
       number = {2},
        pages = {1510-1520},
          doi = {10.1093/mnras/stx930},
archivePrefix = {arXiv},
       eprint = {1704.05850},
 primaryClass = {astro-ph.GA},
       adsurl = {https://ui.adsabs.harvard.edu/abs/2017MNRAS.469.1510B}
}

@ARTICLE{Zubovas_2013,
       author = {{Zubovas}, Kastytis and {Wynn}, Graham A. and {Gualandris}, Alessia},
        title = "{Supernovae in the Central Parsec: A Mechanism for Producing Spatially Anisotropic Hypervelocity Stars}",
      journal = {\apj},
         year = 2013,
        month = jul,
       volume = {771},
       number = {2},
          eid = {118},
        pages = {118},
          doi = {10.1088/0004-637X/771/2/118},
archivePrefix = {arXiv},
       eprint = {1305.3997},
 primaryClass = {astro-ph.GA},
       adsurl = {https://ui.adsabs.harvard.edu/abs/2013ApJ...771..118Z}
}

@ARTICLE{Alexander_2017,
       author = {{Alexander}, Tal},
        title = "{Stellar Dynamics and Stellar Phenomena Near a Massive Black Hole}",
      journal = {\araa},
         year = 2017,
        month = aug,
       volume = {55},
       number = {1},
        pages = {17-57},
          doi = {10.1146/annurev-astro-091916-055306},
archivePrefix = {arXiv},
       eprint = {1701.04762},
 primaryClass = {astro-ph.GA},
       adsurl = {https://ui.adsabs.harvard.edu/abs/2017ARA&A..55...17A}
}

@ARTICLE{Rose_2023,
       author = {{Rose}, Sanaea C. and {Naoz}, Smadar and {Sari}, Re'em and {Linial}, Itai},
        title = "{Stellar Collisions in the Galactic Center: Massive Stars, Collision Remnants, and Missing Red Giants}",
      journal = {\apj},
         year = 2023,
        month = sep,
       volume = {955},
       number = {1},
          eid = {30},
        pages = {30},
          doi = {10.3847/1538-4357/acee75},
archivePrefix = {arXiv},
       eprint = {2304.10569},
 primaryClass = {astro-ph.GA},
       adsurl = {https://ui.adsabs.harvard.edu/abs/2023ApJ...955...30R}
}

@ARTICLE{Dale_2009,
       author = {{Dale}, James E. and {Davies}, Melvyn B. and {Church}, Ross P. and {Freitag}, Marc},
        title = "{Red giant stellar collisions in the Galactic Centre}",
      journal = {\mnras},
         year = 2009,
        month = mar,
       volume = {393},
       number = {3},
        pages = {1016-1033},
          doi = {10.1111/j.1365-2966.2008.14254.x},
archivePrefix = {arXiv},
       eprint = {0811.3111},
 primaryClass = {astro-ph},
       adsurl = {https://ui.adsabs.harvard.edu/abs/2009MNRAS.393.1016D}
}

@ARTICLE{Eisenhauer_2003,
       author = {{Eisenhauer}, F. and {Sch{\"o}del}, R. and {Genzel}, R. and {Ott}, T. and {Tecza}, M. and {Abuter}, R. and {Eckart}, A. and {Alexander}, T.},
        title = "{A Geometric Determination of the Distance to the Galactic Center}",
      journal = {\apjl},
         year = 2003,
        month = nov,
       volume = {597},
       number = {2},
        pages = {L121-L124},
          doi = {10.1086/380188},
archivePrefix = {arXiv},
       eprint = {astro-ph/0306220},
 primaryClass = {astro-ph},
       adsurl = {https://ui.adsabs.harvard.edu/abs/2003ApJ...597L.121E}
}

@ARTICLE{Schoedel_2002,
       author = {{Sch{\"o}del}, R. and {Ott}, T. and {Genzel}, R. and {Hofmann}, R. and {Lehnert}, M. and {Eckart}, A. and {Mouawad}, N. and {Alexander}, T. and {Reid}, M.~J. and {Lenzen}, R. and {Hartung}, M. and {Lacombe}, F. and {Rouan}, D. and {Gendron}, E. and {Rousset}, G. and {Lagrange}, A. -M. and {Brandner}, W. and {Ageorges}, N. and {Lidman}, C. and {Moorwood}, A.~F.~M. and {Spyromilio}, J. and {Hubin}, N. and {Menten}, K.~M.},
        title = "{A star in a 15.2-year orbit around the supermassive black hole at the centre of the Milky Way}",
      journal = {\nat},
         year = 2002,
        month = oct,
       volume = {419},
       number = {6908},
        pages = {694-696},
          doi = {10.1038/nature01121},
archivePrefix = {arXiv},
       eprint = {astro-ph/0210426},
 primaryClass = {astro-ph},
       adsurl = {https://ui.adsabs.harvard.edu/abs/2002Natur.419..694S}
}

@article{Ghez_2000,
	author = {Ghez, A. M. and Morris, M. and Becklin, E. E. and Tanner, A. and Kremenek, T.},
	journal = {Nature},
	number = {6802},
	pages = {349--351},
	title = {The accelerations of stars orbiting the Milky Way's central black hole},
	volume = {407},
	year = {2000}}

@ARTICLE{Genzel_1997,
       author = {{Genzel}, R. and {Eckart}, A. and {Ott}, T. and {Eisenhauer}, F.},
        title = "{On the nature of the dark mass in the centre of the Milky Way}",
      journal = {\mnras},
         year = 1997,
        month = oct,
       volume = {291},
       number = {1},
        pages = {219-234},
          doi = {10.1093/mnras/291.1.219},
       adsurl = {https://ui.adsabs.harvard.edu/abs/1997MNRAS.291..219G}
}

@ARTICLE{Schoedel_2018,
       author = {{Sch{\"o}del}, R. and {Gallego-Cano}, E. and {Dong}, H. and {Nogueras-Lara}, F. and {Gallego-Calvente}, A.~T. and {Amaro-Seoane}, P. and {Baumgardt}, H.},
        title = "{The distribution of stars around the Milky Way's central black hole. II. Diffuse light from sub-giants and dwarfs}",
      journal = {\aap},
         year = 2018,
        month = jan,
       volume = {609},
          eid = {A27},
        pages = {A27},
          doi = {10.1051/0004-6361/201730452},
archivePrefix = {arXiv},
       eprint = {1701.03817},
 primaryClass = {astro-ph.GA},
       adsurl = {https://ui.adsabs.harvard.edu/abs/2018A&A...609A..27S}
}

@article{Schwarz_1978,
  author    = {Schwarz, Gideon},
  title     = {Estimating the Dimension of a Model},
  journal   = {The Annals of Statistics},
  volume    = {6},
  number    = {2},
  pages     = {461--464},
  year      = {1978},
  month     = {03},
  publisher = {Institute of Mathematical Statistics},
  doi       = {10.1214/aos/1176344136},
  url       = {https://doi.org/10.1214/aos/1176344136}
}

@ARTICLE{Ghez_1998,
       author = {{Ghez}, A.~M. and {Klein}, B.~L. and {Morris}, M. and {Becklin}, E.~E.},
        title = "{High Proper-Motion Stars in the Vicinity of Sagittarius A*: Evidence for a Supermassive Black Hole at the Center of Our Galaxy}",
      journal = {\apj},
         year = 1998,
        month = dec,
       volume = {509},
       number = {2},
        pages = {678-686},
          doi = {10.1086/306528},
archivePrefix = {arXiv},
       eprint = {astro-ph/9807210},
 primaryClass = {astro-ph},
       adsurl = {https://ui.adsabs.harvard.edu/abs/1998ApJ...509..678G}
}

@ARTICLE{Gillessen_2017,
       author = {{Gillessen}, S. and {Plewa}, P.~M. and {Eisenhauer}, F. and {Sari}, R. and {Waisberg}, I. and {Habibi}, M. and {Pfuhl}, O. and {George}, E. and {Dexter}, J. and {von Fellenberg}, S. and {Ott}, T. and {Genzel}, R.},
        title = "{An Update on Monitoring Stellar Orbits in the Galactic Center}",
      journal = {\apj},
         year = 2017,
        month = mar,
       volume = {837},
       number = {1},
          eid = {30},
        pages = {30},
          doi = {10.3847/1538-4357/aa5c41},
archivePrefix = {arXiv},
       eprint = {1611.09144},
 primaryClass = {astro-ph.GA},
       adsurl = {https://ui.adsabs.harvard.edu/abs/2017ApJ...837...30G}
}

@ARTICLE{Reid_2007,
   author = {{Reid}, M.~J. and {Menten}, K.~M. and {Trippe}, S. and {Ott}, T. and {Genzel}, R.},
    title = "{Positions and Proper Motions of Stellar SiO Masers near the Galactic Center}",
  journal = {\apj},
     year = 2007,
    month = apr,
   volume = 659,
   number = 1,
    pages = {378-388},
      doi = {10.1086/511635},
   adsurl = {https://harvard.edu}
}

@article{Sakai_2019,
doi = {10.3847/1538-4357/ab0361},
url = {https://dx.doi.org/10.3847/1538-4357/ab0361},
year = {2019},
month = {mar},
publisher = {The American Astronomical Society},
volume = {873},
number = {1},
pages = {65},
author = {Shoko Sakai and Jessica R. Lu and Andrea Ghez and Siyao Jia and Tuan Do and Gunther Witzel and Abhimat K. Gautam and Aurelien Hees and E. Becklin and K. Matthews and M. W. Hosek},
title = {The Galactic Center: An Improved Astrometric Reference Frame for Stellar Orbits around the Supermassive Black Hole},
journal = {The Astrophysical Journal}
}

@article{Metchev_2009,
doi = {10.1088/0067-0049/181/1/62},
url = {https://dx.doi.org/10.1088/0067-0049/181/1/62},
year = {2009},
month = {feb},
publisher = {The American Astronomical Society},
volume = {181},
number = {1},
pages = {62},
author = {Stanimir A. Metchev and Lynne A. Hillenbrand},
title = {THE PALOMAR/KECK ADAPTIVE OPTICS SURVEY OF YOUNG SOLAR ANALOGS: EVIDENCE FOR A UNIVERSAL COMPANION MASS FUNCTION},
journal = {The Astrophysical Journal Supplement Series},
}

@ARTICLE{Haggard_2024,
       author = {{Haggard}, Zo{\"e} and {Ghez}, Andrea M. and {Sakai}, Shoko and {Gautam}, Abhimat K. and {Do}, Tuan and {Lu}, Jessica R. and {Hosek}, Matthew and {Morris}, Mark R. and {Granados}, Sean},
        title = "{The Galactic Center in Color: Measuring Extinction with High-proper-motion Stars}",
      journal = {\aj},
         year = 2024,
        month = oct,
       volume = {168},
       number = {4},
          eid = {166},
        pages = {166},
          doi = {10.3847/1538-3881/ad6cd6},
archivePrefix = {arXiv},
       eprint = {2408.03467},
 primaryClass = {astro-ph.GA},
       adsurl = {https://ui.adsabs.harvard.edu/abs/2024AJ....168..166H}
}

@article{Jia_2020,
   title={The Galactic Center: Improved Relative Astrometry for Velocities, Accelerations, and Orbits near the Supermassive Black Hole},
   volume={873},
   ISSN={1538-4357},
   url={http://dx.doi.org/10.3847/1538-4357/ab01de},
   DOI={10.3847/1538-4357/ab01de},
   number={1},
   journal={The Astrophysical Journal},
   publisher={American Astronomical Society},
   author={Jia, Siyao and Lu, Jessica R. and Sakai, S. and Gautam, A. K. and Do, T. and Hosek, M. W. and Service, M. and Ghez, A. M. and Gallego-Cano, E. and Schödel, R. and Hees, Aurelien and Morris, M. R. and Becklin, E. and Matthews, K.},
   year={2019},
   month=Feb, pages={9} }

@ARTICLE{Trippe_2008,
       author = {{Trippe}, S. and {Gillessen}, S. and {Gerhard}, O.~E. and {Bartko}, H. and {Fritz}, T.~K. and {Maness}, H.~L. and {Eisenhauer}, F. and {Martins}, F. and {Ott}, T. and {Dodds-Eden}, K. and {Genzel}, R.},
        title = "{Kinematics of the old stellar population at the Galactic centre}",
      journal = {\aap},
         year = 2008,
        month = dec,
       volume = {492},
       number = {2},
        pages = {419-439},
          doi = {10.1051/0004-6361:200810191},
archivePrefix = {arXiv},
       eprint = {0810.1040},
 primaryClass = {astro-ph},
       adsurl = {https://ui.adsabs.harvard.edu/abs/2008A&A...492..419T}
}

@ARTICLE{GallegoCano_2018,
       author = {{Gallego-Cano}, E. and {Sch{\"o}del}, R. and {Dong}, H. and {Nogueras-Lara}, F. and {Gallego-Calvente}, A.~T. and {Amaro-Seoane}, P. and {Baumgardt}, H.},
        title = "{The distribution of stars around the Milky Way's central black hole. I. Deep star counts}",
      journal = {\aap},
         year = 2018,
        month = jan,
       volume = {609},
          eid = {A26},
        pages = {A26},
          doi = {10.1051/0004-6361/201730451},
archivePrefix = {arXiv},
       eprint = {1701.03816},
 primaryClass = {astro-ph.GA},
       adsurl = {https://ui.adsabs.harvard.edu/abs/2018A&A...609A..26G}
}

@ARTICLE{Bartko_2010,
       author = {{Bartko}, H. and {Martins}, F. and {Trippe}, S. and {Fritz}, T.~K. and {Genzel}, R. and {Ott}, T. and {Eisenhauer}, F. and {Gillessen}, S. and {Paumard}, T. and {Alexander}, T. and {Dodds-Eden}, K. and {Gerhard}, O. and {Levin}, Y. and {Mascetti}, L. and {Nayakshin}, S. and {Perets}, H.~B. and {Perrin}, G. and {Pfuhl}, O. and {Reid}, M.~J. and {Rouan}, D. and {Zilka}, M. and {Sternberg}, A.},
        title = "{An Extremely Top-Heavy Initial Mass Function in the Galactic Center Stellar Disks}",
      journal = {\apj},
         year = 2010,
        month = jan,
       volume = {708},
       number = {1},
        pages = {834-840},
          doi = {10.1088/0004-637X/708/1/834},
archivePrefix = {arXiv},
       eprint = {0908.2177},
 primaryClass = {astro-ph.GA},
       adsurl = {https://ui.adsabs.harvard.edu/abs/2010ApJ...708..834B}
}
\appendix
\section{Presented observations \& measurements} \label{app:obs}
In Table \ref{tab:astrometry} we present the astrometric measurements for S1-13, where newly reported epochs are marked with asterisks. In Table \ref{tab:rv} we present the RV measurements with newly reported measurements marked with asterisks.

\startlongtable
\begin{deluxetable*}{lcccc}
\tablecaption{Astrometric measurements. Newly reported observations are marked with an asterisk \label{tab:astrometry}}
\tablehead{
  \colhead{Date} & 
  \colhead{X ["]} & 
  \colhead{Y ["]} & 
  \colhead{X error ["]} &
  \colhead{Y error ["]}
}
\startdata
2006.335 & -2.63549 & -0.86959 & 0.00015 & 0.00016 \\
2006.469 & -2.63542 & -0.86892 & 0.00016 & 0.00015 \\
2006.540 & -2.63534 & -0.86863 & 0.00015 & 0.00014 \\
2007.373 & -2.63562 & -0.86479 & 0.00015 & 0.00016 \\
2007.609 & -2.63557 & -0.86357 & 0.00015 & 0.00015 \\
2008.370 & -2.63498 & -0.86029 & 0.00014 & 0.00014 \\
2008.561 & -2.63508 & -0.85927 & 0.00014 & 0.00015 \\
2009.335 & -2.63480 & -0.85561 & 0.00014 & 0.00013 \\
2009.560 & -2.63486 & -0.85462 & 0.00016 & 0.00016 \\
2009.689 & -2.63496 & -0.85432 & 0.00015 & 0.00017 \\
2010.339 & -2.63469 & -0.85121 & 0.00015 & 0.00014 \\
2010.510 & -2.63467 & -0.85037 & 0.00016 & 0.00015 \\
2010.620 & -2.63455 & -0.85000 & 0.00015 & 0.00017 \\
2011.400 & -2.63407 & -0.84646 & 0.00016 & 0.00019 \\
2011.542 & -2.63401 & -0.84593 & 0.00015 & 0.00016 \\
2011.642 & -2.63395 & -0.84540 & 0.00016 & 0.00015 \\
2012.371 & -2.63362 & -0.84186 & 0.00016 & 0.00015 \\
2012.561 & -2.63354 & -0.84099 & 0.00016 & 0.00016 \\
2013.318 & -2.63332 & -0.83745 & 0.00014 & 0.00015 \\
2013.549 & -2.63307 & -0.83640 & 0.00015 & 0.00016 \\
2014.215 & -2.63302 & -0.83297 & 0.00016 & 0.00019 \\
2014.295 & -2.63326 & -0.83235 & 0.00021 & 0.00034 \\
2014.358 & -2.63322 & -0.83274 & 0.00020 & 0.00034 \\
2014.379 & -2.63267 & -0.83249 & 0.00015 & 0.00015 \\
2014.504 & -2.63296 & -0.83164 & 0.00017 & 0.00016 \\
2014.594 & -2.63252 & -0.83142 & 0.00015 & 0.00017 \\
2015.247 & -2.63300 & -0.82828 & 0.00017 & 0.00019 \\
2015.365 & -2.63291 & -0.82729 & 0.00018 & 0.00022 \\
2015.606 & -2.63217 & -0.82657 & 0.00018 & 0.00017 \\
2016.337 & -2.63165 & -0.82300 & 0.00017 & 0.00016 \\
2016.528 & -2.63123 & -0.82204 & 0.00021 & 0.00023 \\
2016.531 & -2.63151 & -0.82192 & 0.00016 & 0.00018 \\
2017.342 & -2.63108 & -0.81848 & 0.00018 & 0.00017 \\
2017.544 & -2.63116 & -0.81718 & 0.00020 & 0.00018 \\
2017.568 & -2.63164 & -0.81679 & 0.00019 & 0.00027 \\
2017.609 & -2.63089 & -0.81680 & 0.00016 & 0.00017 \\
2017.646 & -2.63109 & -0.81656 & 0.00021 & 0.00018 \\
2018.207 & -2.63065 & -0.81422 & 0.00017 & 0.00019 \\
2018.221 & -2.63097 & -0.81440 & 0.00017 & 0.00018 \\
2018.243 & -2.63052 & -0.81386 & 0.00017 & 0.00017 \\
2018.379 & -2.63081 & -0.81393 & 0.00024 & 0.00018 \\
2018.393 & -2.63058 & -0.81321 & 0.00023 & 0.00019 \\
2019.299 & -2.63017 & -0.80911 & 0.00017 & 0.00018 \\
2019.362 & -2.63020 & -0.80888 & 0.00024 & 0.00020 \\
2019.389 & -2.63008 & -0.80869 & 0.00019 & 0.00017 \\
2019.480 & -2.62998 & -0.80839 & 0.00019 & 0.00020 \\
2019.493 & -2.62982 & -0.80848 & 0.00018 & 0.00018 \\
2019.616 & -2.62981 & -0.80768 & 0.00025 & 0.00017 \\
2019.629 & -2.62974 & -0.80772 & 0.00019 & 0.00020 \\
2020.514 & -2.62953 & -0.80336 & 0.00017 & 0.00018 \\
2020.605 & -2.62901 & -0.80315 & 0.00029 & 0.00025 \\
2021.325 & -2.62843 & -0.79934 & 0.00019 & 0.00019 \\
2021.366 & -2.62865 & -0.79919 & 0.00017 & 0.00019 \\
2021.531 & -2.62902 & -0.79826 & 0.00022 & 0.00019 \\
2021.614 & -2.62841 & -0.79797 & 0.00017 & 0.00019 \\
2021.620 & -2.62786 & -0.79828 & 0.00017 & 0.00018 \\
2021.637 & -2.62809 & -0.79814 & 0.00021 & 0.00020 \\
2022.366 & -2.62772 & -0.79467 & 0.00017 & 0.00018 \\
2022.385 & -2.62784 & -0.79461 & 0.00018 & 0.00024 \\
2022.396 & -2.62784 & -0.79450 & 0.00018 & 0.00017 \\
2022.537 & -2.62763 & -0.79431 & 0.00028 & 0.00023 \\
2022.552 & -2.62797 & -0.79405 & 0.00019 & 0.00018 \\
2022.619 & -2.62736 & -0.79344 & 0.00020 & 0.00018 \\
2022.631 & -2.62760 & -0.79327 & 0.00021 & 0.00018 \\
2023.362 & -2.62745 & -0.79001 & 0.00020 & 0.00019 \\
2023.515* & -2.62726 & -0.78926 & 0.00017 & 0.00024 \\
2023.580* & -2.62631 & -0.78895 & 0.00020 & 0.00021 \\
2023.602* & -2.62641 & -0.78892 & 0.00021 & 0.00021 \\
2023.605* & -2.62636 & -0.78892 & 0.00021 & 0.00021 \\
2023.609* & -2.62666 & -0.78866 & 0.00020 & 0.00021 \\
2024.606* & -2.62612 & -0.78375 & 0.00018 & 0.00019 \\
2025.358* & -2.62561 & -0.78057 & 0.00020 & 0.00021 \\
2025.361* & -2.62491 & -0.78035 & 0.00019 & 0.00021 \\
\enddata
\end{deluxetable*}
\startlongtable
\begin{deluxetable*}{lccccc}
\tablecaption{RV measurements for S1-13. Newly reported observations are marked with an asterisk \label{tab:rv}}
\tablehead{
  \colhead{Date} & 
  \colhead{$V_{los}$ [km/s]} & 
  \colhead{$V_{los}$ error [km/s]} & 
  \colhead{SNR} &
  \colhead{Filter} & 
  \colhead{Instrument}
}
\startdata
2006.494182 &  -759.98 & 5.66 & 17 & Kn3 & OSIRIS \\
2008.563389 &  -762.46 & 6.80 & 22 & Kn3 & OSIRIS \\
2009.344285 &  -742.37 & 5.66 & 19 & Kn3 & OSIRIS \\
2014.376482 &  -756.00 & 5.11 & 16 & Kn3 & OSIRIS \\
2014.379230 &  -758.97 & 3.91 & 21 &  Kn3 & OSIRIS \\
2015.597073 &  -760.18 & 5.82 & 13 &  Kn3 & OSIRIS \\
2018.362812 & -738.44 & 2.46 & 18 & K & NIFS \\
2020.577083*& -748.45 & 3.65 & 34 & Kn3 & OSIRIS \\
2025.382619* &  -734.77 & 2.88  & 33 & Kn3 & OSIRIS \\
2025.565603* &  -733.69 & 3.45 & 27 &  Kn3 & OSIRIS \\
2026.392821* &  -727.98 & 3.00  & 24 & Kn3 & OSIRIS \\
2026.540210* &  -735.24 & 3.25  & 24  & Kn3 & OSIRIS \\
2026.551177* &  -731.57 & 3.34  & 23 & Kn3 & OSIRIS \\
\enddata
\end{deluxetable*}
\end{document}